\documentclass[12pt,fleqn]{article}
\usepackage{amsfonts}
\usepackage{amsmath}
\DeclareMathOperator*{\argmin}{arg\,min}

\usepackage{amssymb}
\usepackage{a4wide}
\usepackage{xparse}
\usepackage{float}
\usepackage[multiple]{footmisc}
\usepackage{graphicx}
\usepackage{authblk}

\usepackage{lscape}
\usepackage{mathpazo}
\usepackage[hidelinks]{hyperref}
\usepackage{chngcntr}
\usepackage[round]{natbib}
\usepackage{rotating}
\numberwithin{equation}{section}
\usepackage{color}
\usepackage{setspace}
\usepackage{dcolumn}
\usepackage{booktabs}
\usepackage[medium]{titlesec}
\usepackage{booktabs}
\usepackage{multirow}
\usepackage{threeparttable}
\usepackage{caption}

\usepackage{subcaption}
\usepackage{threeparttable}
\usepackage{multirow}
\usepackage{longtable}

\usepackage{tabularx}

\usepackage{bm} 

\newcommand{\f}{\mathbf{f}}

\newcommand{\w}{\mathbf{w}}

\usepackage{enumitem}
\usepackage{siunitx}[=v2] 
\newcolumntype{d}[1]{D{.}{.}{#1}}

\def\*#1{\mathbf{#1}}
\def\+#1{\boldsymbol{#1}}

\usepackage[margin=0.75in,paper=letterpaper]{geometry}

\allowdisplaybreaks
\newcommand{\sW}{s_{w}}
\newcommand{\sF}{s_{f}}

\newcommand{\Wtot}{\boldsymbol{\mathcal{W}}}

\begin{document}
\setlength{\baselineskip}{0.5cm}
\title{\bf Joint Selection of Cross-Section Averages and Predictors in Factor-Augmented Forecasts }
{
  \author[1]{Jan Ditzen}
  \author[2]{Christina Maschmann}
		\author[3]{Ovidijus Stauskas}
\affil[1]{BI Norwegian Business School, Department of Data Science and Analytics}
        \affil[2]{Lund University, Department of Economics }
  \affil[3]{BI Norwegian Business School, Department of Economics}
  
		\maketitle
	}
\author{}
\maketitle
\begin{abstract}
    \textit{We develop the Information Criteria, which consistently select estimated factors used in factor-augmented forecasts. Instead of extracting factors by principal components, we use cross-sectional averages to proxy them, which is a natural choice in large macroeconomic databases. Data driven selection is important because practitioners typically face too large a number of factor proxies, which does not guarantee improvements in forecast accuracy. Also, factor-augmented forecasts usually treat the baseline observed variables as known, which is unrealistic in practice. We introduce uncertainty around this set of variables so that our criteria conduct a consistent joint selection by properly taking factor approximation error into account and demonstrate gains in forecasting accuracy in practice}.   
\end{abstract}


    \section{Introduction}
Factor-augmented forecast models have long been a popular approach in the forecasting literature, both practical and theoretical. They give rise to a parsimonious way of describing and utilizing the predictive content of many series with the help of a small number of latent factors that drive the variation in large datasets (see e.g. \citealp{stock2002forecasting}, or \citealp{stock2016dynamic}). Factors typically augment a linear forecasting model with some baseline predictors that are known to a forecaster, such as a lag of the target variable, or a long-term mean. \\

\noindent As factors are unobserved, the workhorse in the literature to extract them has been the principal components (PC) method (see \citealp{bai2002determining}). It uses eigenvectors associated with the largest eigenvalues of the second sample moment of the data matrix. Since they are only estimates, a great care has been taken in the literature to control the estimation error when producing forecasts or testing hypotheses associated with the model parameters (see e.g. \citealp{bai2006confidence}; \citealp{gonccalves2017tests}; or \citealp{margaritella2026new}), and select the correct number of factors (see \citealp{AhnHorenstein2013}). Since \cite{stock1998diffusion}, the latter has long been instrumental to producing efficient forecasts, especially in small samples.  \\

\noindent The continuous advancement of high-dimensional datasets, such as FRED-MD (see \citealp{McCrackenNg2016}), FRED-QD (\citealp{mccracken2020fred}), and their European counterpart EA-MD-QD by \cite{BarigozziEtAl2024}, also initiated the development of an alternative approach to factor-augmented forecasts. Such large macroeconomic databases have a standard and natural structure, where the predictors are organized into large blocks, such as consumption, money aggregates, or exchange rates. Due to similarities, the series are clearly correlated within the blocks, but factor-driven co-movement across them is also expected. This structure has attracted much interest and has been used to identify the series that represent each block ``best'' so that the factor extraction by the PC would be more efficient (see \citealp{alvarez2016aggregate}). However, the blocks naturally lend themselves to a direct factor estimation without any a priori discrimination. This involves cross-sectional averages (CAs) of the blocks at each time period so that the idiosyncratic noise becomes negligible. Using CAs as proxies for factors was first proposed by \cite{pesaran_estimation_2006} in a typical panel data setting, and was adapted to time series forecasting by \cite{karabiyik2021forecasting}, who demonstrated asymptotic validity of CAs when estimating model parameters and conducting hypothesis testing. \\

\noindent Given this breakthrough, subsequent theoretical studies (see \citealp{stauwest2022tests}, and \citealp{MoricoStauskas2026}) explored CA versions of tests of equal forecast accuracy for nested models by \cite{clark2001tests} and \cite{pitarakis2025novel}. Their conclusion is that such tests retain their crucial theoretical properties under different empirically relevant assumptions, such as deviations from stationarity or weak dependence in the model errors. In addition, they reveal that CA-estimated factors improve simple forecast models in both simulations and empirical exercises. \\

\noindent Although this new direction is theoretically promising and very user-friendly, the problem of selecting the right number of CAs remains unsolved. The key contribution of this study is the resolution of the issue. In the PC setting, estimated factors have a natural ordering due to the growth of the eigenvalues (see \citealp{bai2023approximate}), but CAs do not have that. Here, factors are only uncovered up to a linear transformation, which typically provides a sufficient but overspecified estimate of the factor space (see \citealp{krs2017}). However, being able to consistently estimate the factor space does not mean improving the accuracy of the forecast. Indeed, databases such as FRED-MD-QD or EA-MD-QD contain no less than 10 blocks of potential predictors, suggesting as many factor estimates, but the true number of factors is likely to be much smaller. Although the second-step estimates of the parameters of the forecasting model are still consistent, inference is only conservative (see Theorem 3.3 in \citealp{karabiyik2021forecasting}), since the variance of excess estimates produces a non-negligible effect. More generally, inclusion of too 
many factors often results in inefficiency and might even lead to a model that over-fits the data (see a discussion in \citealp{mw2023}). Another layer of this issue is that not all the factors extracted from a large database are relevant to forecast a particular target series (see \citealp{gk2013}).   \\

\noindent Inefficiency and over-fitting issues can only be amplified if the factor estimates augment an already large set of baseline observable predictors. Indeed, the second drawback of the procedure is the remaining uncertainty around the ``known'' observed predictors, which are almost always taken as given, and only uncertainty about factors is considered (see further examples in e.g. \citealp{gonccalves2014bootstrapping}, \citealp{yan2022factor}, or \citealp{pitarakis2023direct}). However, even the baseline model with observables can be misspecified. An obvious practical example of this is the selection of the lag length if the dynamics of the target variable is suspected to have predictive power (see the discussions in \citealp{gk2013}, and \citealp{tw2025}). This problem is not specific to factors estimated by CAs, as it is concerning in the PC setting as well. However, here it is even more relevant as we augment an uncertain set of observables with CAs that are more prone to over-fitting in the first place. \\

\noindent In this study, we address the two selection issues by designing the Information Criterion (IC) to select the minimal relevant set of CAs and observables \textit{jointly}. Our contribution is to connect the theoretical results on IC under CAs in \cite{mw2023} and \cite{dest2024} for generic panels with the use of the special selection penalties of \cite{tw2025} in the PC context. The key observation of the latter study is that we should not only penalize both sets of variables (observables and CAs) when minimizing the mean squared forecast error (MSFE), but also that the penalties must depend on both length of time series and size of cross-section. This is so because the factor estimation error affects the selection of the observables, as they are typically correlated with the original underlying factors. We demonstrate that this continues to hold in the CAs setting under a variety of empirically relevant assumptions. Moreover, when the minimal set of CAs that asymptotically span the factor space is non-unique, we show that the selected set is the one that minimizes the MSFE. The simulation evidence supports our theoretical findings by revealing a high correct selection frequency, and our empirical application gives practical guidance on forecasting with EA-MD-QD and FRED-MD-QD datasets.  \\

\noindent The remainder of the paper is organized as follows. Section 2 introduces the setup, several versions of IC and assumptions. Section 3 presents our theoretical results, while Section 4 provides supporting simulation evidence. In Section 5, we compare forecasting exercises in the European Area (EA-MD-QD), while results for the United States (FRED-MD-QD) are placed in the online supplement. \textbf{Notation}: $a$, $\*a$ and $\*A$ correspond to a scalar, a vector, and a matrix, respectively, where the latter is typically is stacked over time. Frobenius (Euclidean) norm is $\|\*A \|=\mathrm{tr}(\*A'\*A)$, where $\mathrm{tr}(.)$ is trace. Moreover, $\mathrm{rk}(\*A)$ and $\*A^+$ represent rank and Moore-Penrose inverse, respectively. Thus, $\*P_\*A=\*A(\*A'\*A)^+\*A'$ and $\*M_\*A=\*I-\*P_\*A$, in case $\*A$ is not of full column rank. CA is given by $\overline{\*A}=\frac{1}{N}\sum_{i=1}^N\*A_i$, and $|\mathcal{S}|$ gives the cardinality of a set $\mathcal{S}$. By $\to_p$ we denote convergence in probability, and $C_{N,T}=\min\{\sqrt{N},\sqrt{T} \}$. By $c>0$ we represent a generic positive constant with possibly different values in different formal statements. 

\section{Econometric Setup} \label{sec-setup}
We consider the following forecasting model for a horizon $h\geq 1$: 
\begin{align}\label{main_model}
    y_{t+h}=\+\theta'\*w_t + \+\beta'\*f_t+u_{t+h}=\*z_t'\+\delta+u_{t+h},
\end{align}
where $y_t$ is a target variable, and $\*z_t=(\*w_t', \*f_t')'\in \mathbb{R}^{s_w^0+s_f^0}$ are the predictors with $\+\delta=(\+\theta',\+\beta')'\in \mathbb{R}^{s_w^0+s_f^0}$. The forecast error $u_t$ is mean-zero, and $\*w_t$ summarizes the observed predictors. The vector $\*f_t$ is latent and is represented by a fixed number of factors that summarize the predictive content of many co-moving series, which is a typical representation in the PC literature as well (see \citealp{bai2002determining}). In particular, we have $\*x_{i,t}\in \mathbb{R}^m$, which loads on $\*f_t$, which means that
\begin{align}\label{X_var}
    \*x_{i,t}=\+\Lambda_i'\*f_t+\*e_{i,t}, \hspace{2mm} i=1,\ldots, N; \hspace{2mm}t=1,\ldots,T,
\end{align}
where $\*e_{i,t}\in \mathbb{R}^m$ is an idiosyncratic component and $\+\Lambda_i \in \mathbb{R}^{s_f^0\times m}$ is the loading matrix that measures how strongly the series in $\*x_{i,t}$ are driven by the set of common factors $\*f_t$.\\

\noindent Here, $m$ is finite, which is instructive when formalizing the block representation of the datasets in the center of this study. Specifically, let $M$ be the total number of series. They are grouped in $m$ blocks, where $\mathcal{I}_j = \{1_j, \dots, N_j\}$ is the set of indexes of the series contained in each block for $j = 1, \dots, m$. This implies that $\*x_{i,t}$ is a panel data variable, where $\* x_{i,t} = [x_{i_1,t}, \dots, x_{i_m,t}]^\prime \in \mathbb{R}^m$. Thus, $x_{i_j,t}$ becomes the predictor $i$ of block $j$ in the time period $t$. Clearly, we can allow for blocks of different sizes as is the case in practice. For simplicity of notation and without loss of generality, we assume that every block has the same number of predictors $N = M/m$, which means that $i_j=i$ for $i=1,\ldots, N$. We consider the varying block sizes in simulations. \\

\noindent  We can obtain the estimate of the latent factors using CAs as suggested in \cite{pesaran_estimation_2006}: 
\begin{align}\label{CAs}
\widehat{\*f}_t = \overline{\* x}_t=\overline{\+\Lambda}'\*f_t+\overline{\*e}_t.
\end{align}
 Note that for every fixed $t=1,\ldots, T$, we have $\left\|\overline{\*e}_t\right\|=O_p(N^{-1/2})$ under various empirically relevant assumptions, such as weak cross-section dependence (see e.g. \citealp{pesaran2011large}), and so the  factors are identified up to a linear transformation, which is $\overline{\+\Lambda}$. Therefore, given that $\mathrm{rk}(\overline{\+\Lambda})=s_f^0$, we obtain 
\begin{align}\label{MP_solved}
    \*f_t= (\overline{\+\Lambda}')^+\widehat{\*f}_t+O_p(N^{-1/2}),
\end{align}
which justifies using averages to approximate the factors up to a linear transformation. Clearly, if $m=s_f^0$, then $\overline{\+\Lambda}^+=\overline{\+\Lambda}^{-1}$, which is equivalent to knowing the number of factors $s_f^0$. Hence, the total number of feasible predictors is given by $\widehat{\*z}_t=(\*w_t',\widehat{\*f}_t')'\in \mathbb{R}^{s_w^0+m}$, which in turn can be utilized to generate forecasts $\widehat{y}_{t+h|t}=\widehat{\+\delta}'\widehat{\*z}_t$ or to perform hypothesis testing on $\+\delta=(\+\theta',\+\beta')'$. 
    \subsection{Information Criterion}
  We start exploring a considerable degree of uncertainty with respect to the model in (\ref{main_model}). The number of block-averages, which proxy $\*f_t$, suggested by the data structure typically exceeds the number of factors ($m>s_f^0$). Using all of them in $\widehat{\*z}_t$ is likely to cause inefficiency (see a discussion in \citealp{mw2023}), or it may complicate the standard errors of $\widehat{\+\beta}$ and force researchers to resort to conservative hypothesis testing (see \citealp{karabiyik2021forecasting}). Typically, $\*w_t$ is taken as given, or it is argued that it only contains a small number of series decided on by experienced forecasters (see e.g \citealp{bai2006confidence}, \citealp{karabiyik2021forecasting}, or \citealp{MoricoStauskas2026}). In practice, the order of lags is unknown, should $\*w_t$ contain dynamics of $y_t$. Generally, datasets contain a large pool of possible predictors.\\

    \noindent In what follows, we stack the variables over time into matrices or vectors with $T-h$ rows because of the $h$-steps-ahead setting. The total set of available observed predictors is given by $\Wtot \in \mathbb{R}^{(T-h)\times k}$, so that a \textit{selected} subset of predictors is given by $\*W(s_w)=\Wtot\*Q_w$ for a selection matrix $\*Q_w\in \mathbb{R}^{k\times s_w}$ (we have $1\leq  s_w\leq k$), which produces the index set $\mathcal{S}_w$ with $|\mathcal{S}_w|=s_w$. We can practically construct $\Wtot$ by using the idea of \cite{alvarez2016aggregate} to pick a single representative per block. For example, in each block, we pick the series with the largest average pair-wise correlation with the block peers. Similarly, a selected subset of CAs is given by $\overline{\*X}(s_f)=\widehat{\*F}(s_f)=\widehat{\*F}\*Q_f=\*F\overline{\+\Lambda}(s_f)+\overline{\*E}(s_f)$ for a selection matrix $\*Q_f\in \mathbb{R}^{m\times s_f}$ (we have $1\leq s_f\leq m$), which produces the index set $\mathcal{S}_f$ with $|\mathcal{S}_f|=s_f$. The total set of predictors utilized is then $\widehat{\*Z}(s_w,s_f)=[\*W(s_w), \widehat{\*F}(s_f)]$. Naturally, $\*W(s_w^0)=\Wtot\*Q_w^0=\*W$ and $\widehat{\*F}(s_f^0)=\widehat{\*F}\*Q_f^0$, where both selection matrices pick the correct number of observables and CAs, respectively. This provides $\widehat{\*Z}(s_w^0, s_f^0)=[\*W(s_w^0), \widehat{\*F}(s_f^0)]$ with $\mathcal{S}_z^0=\mathcal{S}_w^0\times \mathcal{S}_f^0$. For $s_w=k$ and $s_f=m$, the index sets are $\mathcal{S}_{\Wtot}$ and $\mathcal{S}_{\overline{\*X}}$, which represent the search domain.  \\

    \noindent We define the Information Criterion (IC) similarly to \cite{gk2013} and \cite{tw2025}: 
    \begin{align}\label{IC_eq}
        \mathrm{IC}(s_w, s_f)=\frac{T}{2}\log(\widehat{\sigma}^2(s_w, s_f))+s_wp_{NT,w}+s_fp_{NT,f},
    \end{align}
    where $\widehat{\sigma}^2(s_w, s_f)=T^{-1}\*y'\*M_{\widehat{\*Z}(s_w,s_f)}\*y$ is a mean squared forecast error (MSFE) under estimated $\*F$, and $p_{NT,j}$ for $j\in \{w,f \}$ represent penalties on both sets of predictors, such that $p_{NT,j}\to \infty$ as $(N,T)\to \infty$.  \\
    
    \noindent In order to select the index sets of observed predictors and CAs, we minimize the IC:
    \begin{align}
        \widehat{\mathcal{S}}_z=\widehat{\mathcal{S}}_w\times \widehat{\mathcal{S}}_f=\argmin_{\mathcal{S}_w\subseteq \mathcal{S}_{\Wtot} , \mathcal{S}_f\subseteq\mathcal{S}_{\overline{\*X}}}\mathrm{IC}(s_w,s_f),
    \end{align}
    which is achieved by a grid-search over $2^{k+m}-1$ variable combinations excluding an empty set as customary in the literature (see \citealp{mw2023}). Note that both penalties depend both $N$ and $T$, although only the selection of $\mathcal{S}_f^0$ is \textit{explicitly} affected by the factor estimation error as shown in (\ref{MP_solved}). However, because $\*F$ and $\*W$ are allowed to be correlated, the factor estimation error spills over into the selection process of $\mathcal{S}_w^0$.\footnote{This fact was overlooked by \cite{gk2013}, but it was rectified by \cite{tw2025} in the context of PC. We bring this idea to CAs. In total, \cite{tw2025} test 6 different penalties. For brevity, we focus on only 3 that take the factor approximation error into account properly.  } In total, we consider 3 different penalties with the latter property, thus giving rise to 3 different types of IC, similarly to \cite{gk2013}:
    \begin{align}
        &\textbf{\textit{BICM:}} \hspace{2mm} p_{NT,w}=\log(T)\left(1+TN^{-1} \right), \hspace{2mm} p_{NT,f}=\frac{1}{2}\log(C_{N,T}^2)\left(1+TN^{-1} \right),\label{BICM}\\
        &\textbf{\textit{HQCIM:} }\hspace{2mm} p_{NT,w}=\log\log(T)\left(1+TN^{-1} \right), \hspace{2mm} p_{NT,f}=\log\log(C_{N,T}^2)\left(1+TN^{-1} \right),\label{HQCIM}\\
        &\textbf{\textit{ICM:}}\hspace{2mm} p_{NT,w}=p_{NT,f}=\frac{1}{2}\log(C_{N,T}^2)\left(1+TN^{-1} \right).\label{ICM}
    \end{align}
    The penalties in (\ref{BICM}) and (\ref{HQCIM}) give different weights to the observed predictors versus CAs. HQCIM provides penalties that generally diverge slower than those in BICM. ICM in (\ref{ICM}) distributes the weight equally and coincides with the penalty considered in \cite{bai2002determining} in the PC context. We compare the finite sample performance of (\ref{BICM}) - (\ref{ICM}) in the simulations, while our theory is formulated for a general IC with penalties that satisfy specific assumptions. 
    \\

    \noindent \textbf{Remark 1}. \textit{Equations (\ref{main_model}) and (\ref{X_var}) share the same common factors $\*F$, since we focus on the joint selection of observables and CAs. However, we can deepen the selection problem. In particular, we can let $\*y$ depend on $\*F^*\in \mathbb{R}^{(T-h)\times s_f^0}$, while $\*X_i$ is driven by $\*F\in \mathbb{R}^{(T-h)\times r}$, so that $\*F^*\subseteq \*F$ ($s_f^0\leq r$). Therefore, we can allow some factors that underlie a high-dimensional dataset, but that are irrelevant to forecasting $\*y$. In this scenario, IC in (\ref{IC_eq}) will conduct a two-step procedure: 1) it will select $S_f^0$, and subsequently, 2) it will discover $S_{f^*}^0\subseteq S_f^0$. In our theory, we consider $\*F^*=\*F$ (and $s_f^0=r$), which is for notational simplicity only, because we can re-parameterize $\*F\+\beta=\*F^*\+\beta^*$ for $\+\beta=[\+\beta^{*\prime},\*0_{r-s_f^0}']'$. In fact, this additional complication is explored in our Monte Carlo simulations}.\\

    \noindent \textbf{Remark 2}. \textit{The versions of IC considered in \cite{mw2023} or \cite{dest2024} are different from the one in (\ref{IC_eq}), beyond the fact that the former are only concerned with selection of CAs (and  follow the form of IC in \citealp{bai2002determining}). There, $p_{N,T}\to 0$ as $(N,T)\to \infty$, and the objective function is not scaled by $T/2$. However, both representations are equivalent, since we can divide both sides of (\ref{IC_eq}) by $T/2$ and define $q_{NT,j}=2T^{-1}p_{NT,j}\to 0$ for $j\in \{w,f \}$ (the eventual requirement). We can do this, because  for any $\mathcal{S}_w$ and $\mathcal{S}_f$, we have $\mathbb{P}\left(\mathrm{IC}(s_w,s_f)<\mathrm{IC}(s_w^0,s_f^0)\right)=\mathbb{P}\left(2T^{-1}\mathrm{IC}(s_w,s_f)<2T^{-1}\mathrm{IC}(s_w^0,s_f^0)\right)$. Therefore, $T/2$ is embedded in both representations. This is also necessary, as IC originates from a concentrated Gaussian log-likelihood where the factor of $T/2$ is present}. 
    \subsection{Assumptions}
    Our theoretical results are based on the following set of assumptions. \\
    
    \noindent \textbf{Assumption 1.} $\mathbb{E}(u_{t}|\mathcal{F}_{t-h})=0$, $\mathbb{E}(u^2_{t}|\mathcal{F}_{t-h})=\gamma_t$ with $\mathbb{E}(\gamma_t)=\sigma_t^2$, $\lim_{T\to \infty}\frac{1}{T}\sum_{t=1}^{T-h}\sigma_t^2=\sigma^2$ and $\sup_{1\leq t \leq T-h} \sigma_t^2<\infty$, where $\mathcal{F}_t$ is the sigma-algebra generated by $\{\mathbf{z}_t,\mathbf{z}_{t-1},...,\*X_t, \*X_{t-1},\ldots, y_t, y_{t-1},\ldots\}$. Also, $Cov(u_{t}, u_{t+j})=\gamma_u(j)$ with $\sup_{0<|j|<|h-1| }|\gamma_u(j)|<\infty$. \\

\noindent \noindent \textbf{Assumption 2.} Let $\boldsymbol{\mathcal{Z}}=[\boldsymbol{z}_{h+1},\boldsymbol{z}_3, \ldots, \boldsymbol{z}_{T} ]'=[\Wtot, \*F]\in \mathbb{R}^{(T-h)\times (k+s_f^0)}$. Then 
\begin{align*}
    T^{-1}\boldsymbol{\mathcal{Z}}'\boldsymbol{\mathcal{Z}}\to_p \+\Sigma_{\boldsymbol{\mathcal{Z}}\boldsymbol{\mathcal{Z}}}=\begin{bmatrix}
        \+\Sigma_{\Wtot\Wtot} & \+\Sigma_{\Wtot \*F}\\
        \+\Sigma_{\Wtot \*F}' & \+\Sigma_{\*F\*F }
    \end{bmatrix}
\end{align*}
 positive definite. Also,  $\mathbb{E}(\left\| \boldsymbol{z}_t\right\|^2)<\infty$ uniformly in $t$.\\

 \noindent \textbf{Assumption 3.} The panel error process $\{ \*e_{i,t}\}$ is a covariance stationary process with $\mathbb{E}(\*e_{i,t})=\*0_{m\times 1}$, $\mathbb{E}(\*e_{i,t}\*e_{i,t}')=\+\Sigma_{\*e\*e,i,t}$ with $\+\Sigma_{\*e\*e}=\lim_{(N,T)\to \infty}\frac{1}{NT}\sum_{i=1}^N\sum_{t=1}^T\+\Sigma_{\*e\*e,i,t}$ positive definite and absolute summable covariances. Also, $\mathbb{E}(\left\|\*e_{i,t} \right\|^4)<\infty$ uniformly. Moreover, 
 \begin{align*}
     \left\| \frac{1}{NT}\sum_{i=1}^N\sum_{j=1}^N\sum_{t=1}^{T-h}\sum_{s=1}^{T-h}\mathbb{E}(\*e_{i,t}\*e_{j,s}') - \+\Omega_{\*e\*e} \right\|\to 0
 \end{align*}
 as $(N,T)\to \infty$ for a positive definite $\+\Omega_{\*e\*e}$.\\

 \noindent \textbf{Assumption 4.} 1) $\boldsymbol{z}_t$, $u_{r}$ and $\mathbf{e}_{i,s}$ are mutually independent for all $t$, $r$, $s$ and $i$; 2) $\gamma_t$ is independent of $\boldsymbol{z}_t$ and $\mathbf{e}_{i,s}$ for all $t$, $s$ and $i$.  \\

\noindent \textbf{Assumption 5.} $\boldsymbol{\Lambda}_i$ is a non-random matrix, such that $\overline{\boldsymbol{\Lambda}}\to \boldsymbol{\Lambda}$ as $N\to \infty$ and $\overline{\boldsymbol{\Lambda}}=[\overline{\boldsymbol{\Lambda}}_{s_f^0}, \overline{\boldsymbol{\Lambda}}_{-s_f^0}]$, where $\overline{\boldsymbol{\Lambda}}_{-s_f^0}\in \mathbb{R}^{s_f^0\times (m-s_f^0)}$ and $\overline{\boldsymbol{\Lambda}}_{s_f^0}\in\mathbb{R}^{s_f^0 \times s_f^0}$ is full rank for all $N$, including $N\to \infty$, and $\|\boldsymbol{\Lambda}_i\|<\infty$. Here, $\overline{\+\Lambda}_{s_f^0}=\overline{\+\Lambda}\*Q_f^0=\overline{\+\Lambda}(s_f^0)$. We assume that $\*Q_f^0$ selects CAs with indices corresponding to the unique index set $\mathcal{S}_f^0$. If $m=s_f^0$, then $\overline{\boldsymbol{\Lambda}}=\overline{\boldsymbol{\Lambda}}_{s_f^0}$.\\

\noindent \textbf{Assumption 6.} The true parameter $\+\beta \in \mathbb{R}^{s_f^0}$ is such that 
\begin{align*}
    \+\beta \notin \mathrm{span}(\overline{\+\Lambda}(s_f))
\end{align*}
for $s_f<s_f^0$. \\

\noindent The assumptions above are a mixture of more primitive and higher-level conditions. Assumption 1 considers the potentially correlated forecast error, which follows the $MA(h-1)$ process, in this case. Under $h=1$, Assumption 1 implies Martingale Difference Sequence (MDS). It can be conditionally heteroskedastic. For instance, we can let the conditional variance $\gamma_t$ represent ARCH/GARCH effects, thus by the law of total variance $\mathbb{V}ar(u_t)=\sigma^2_t$ which can still depend on time, and we only require it to be uniformly bounded. We can let $u_{t}$ exhibit these rather general features, since our aim is to select the appropriate model and not to estimate $\sigma^2$. Assumption 2 subsumes many possible dependence types of our observed and latent predictors, and a similar requirement can be found in \cite{stauwest2022tests}. The key difference is that we include the \textit{total set} of available observed predictors $\Wtot$. The reason for this is that Schur complements of the diagonal blocks of $T^{-1}\boldsymbol{\mathcal{Z}}'\boldsymbol{\mathcal{Z}}$, also have positive definite limits. This is an implication central to our proofs.\\

\noindent Assumptions 3 and 4 are standard and are comparable to their counterparts in \cite{karabiyik2021forecasting}. We rely on a high-level condition to simultaneously allow for weak dependence over time and cross-section. Independence in Assumption 4 can be relaxed at the expense of higher moment requirements. Assumption 5 makes the factor loadings deterministic, which is quite general, but they can be made stochastic by assuming, for example, an additive structure $\+\Lambda_i=\+\Lambda+\+\Pi_i$, where $\+\Pi_i$ is a zero-mean IID matrix. Similarly to \cite{mw2023}, we assume that there exists a unique index set $\mathcal{S}_f^0$ with $|\mathcal{S}_f^0|=s_f^0$. We also discuss implications of multiple such sets since there might exist several combinations of CAs that span the factor space. We relax this assumption in Section 3.2. Note that $\mathcal{S}_w^0$ is unique by definition. \\

\noindent Assumption 6 can be seen as strengthening the identification condition in Assumption 5 that is needed in our context. In particular, to demonstrate that MSFE under $\widehat{\*F}(s_f)$ for $s_f<s_f^0$ is larger than MSFE under $\widehat{\*F}(s_f^0)$, we explore quadratic forms in $\+\beta_2$, which is a sub-vector of $\+\beta$  associated with omitted $s_f^0-s_f$ CAs. However, as we identify factors only up to a linear transformation, we effectively work with $\+\gamma=[\+\gamma_1',\+\gamma_2']'=\overline{\+\Lambda}(s_f^0)^{-1}\+\beta$. Having $\+\beta_2\neq \*0_{s_f^0-s_f}$ is not enough since we need $\+\gamma_2\neq  \*0_{s_f^0-s_f} $, and Assumption 6 guarantees it. Note that $\overline{\+\Lambda}(s_f^0)=[\overline{\+\Lambda}(s_f), \overline{\+\Lambda}(s_f)^c]\in \mathbb{R}^{s_f^0\times s_f^0}$. Hence, we require that the target factor combination is not contained in the linear space spanned by the selected $s_f$ combinations. Equivalently, its representation in the basis formed by the selected $s_f$ linearly independent combinations has a non-zero component corresponding to the $s_f^0-s_f$ omitted directions.
\section{Theoretical Results}
\subsection{Main Results}
We start by exploring how well $\mathrm{IC}(s_w, s_f)$ evaluated at arbitrary $\mathcal{S}_w$ and $\mathcal{S}_f$ approximates $\mathrm{IC}(s_w^0, s_f^0)$, which is its counterpart evaluated at the true index sets $\mathcal{S}_w^0$ and $\mathcal{S}_f^0$. Using the properties of natural logarithm, we obtain the following: 
\begin{align}
 \mathrm{IC}(s_w, s_f)-  \mathrm{IC}(s_w^0, s_f^0)&=\frac{T}{2}\log\left(1+\frac{\widehat{\sigma}^2(s_w,s_f)-\widehat{\sigma}^2(s_w^0,s_f^0)}{\widehat{\sigma}^2(s_w^0,s_f^0)} \right)\notag\\
 &+(s_w-s_w^0)p_{NT,w}+(s_f-s_f^0)p_{NT,f},
\end{align}
where $s_j-s_f^0$ is either positive (over-selection), negative (under-selection) or $0$ (correct selection) for $j\in \{w,f \}$. In addition, it is not difficult to demonstrate that, using (\ref{MP_solved}) under $s_w=s_w^0$ and $s_f=s_f^0$, we obtain $\widehat{\sigma}^2(s_w^0, s_f^0)\to_p \sigma^2>0$ as $(N,T)\to \infty$. Therefore, we further inspect the asymptotic properties of the difference in MSFE across different scenarios. Proposition 1 gives the result. \\

\noindent \textbf{Proposition 1.} \textit{Let Assumptions 1-6 hold. Then we have the following: }
\textit{
\begin{itemize}
    \item[(a)] if $\mathcal{S}_w\subseteq \mathcal{S}_w^0 $ and   $\mathcal{S}_f\subseteq \mathcal{S}_f^0 $ (underspecification), then
    \begin{align*}
        \widehat{\sigma}^2(\sW,\sF) -\widehat{\sigma}^2(s_w^0,s_f^0) \to_p c>0
    \end{align*}
    \item[(b)] if $\mathcal{S}_w^0\subseteq \mathcal{S}_w $ and   $\mathcal{S}_f^0\subseteq \mathcal{S}_f$ (overspecification), then
    \begin{align*}
        \widehat{\sigma}^2(\sW,\sF) -\widehat{\sigma}^2(s_w^0,s_f^0) =O_p(C_{N,T}^{-2}),
    \end{align*}
    \item[(c)] if $\mathcal{S}_w^0\subset \mathcal{S}_w $ and   $\mathcal{S}_f\subset \mathcal{S}_f^0$ or vice versa (mixed cases), then 
    \begin{align*}
        \widehat{\sigma}^2(\sW,\sF) -\widehat{\sigma}^2(s_w^0,s_f^0)\to_p c>0
    \end{align*}
\end{itemize}
as $(N,T)\to \infty$. 
}\\

\noindent Part (a) coincides with a classical result in the IC literature. If the number of variables is underspecified, the MSFE is inconsistent for $\sigma^2$. In this particular case, $\widehat{\sigma}^2(s_w,s_f)=\widehat{\sigma}^2(s_w^0,s_f^0)+b_{NT}$, where $b_{NT}$ is a bias term. It is effectively a quadratic form in $\overline{\*Z}^c\+\eta$, where $\overline{\*Z}^c=[\*W(s_w)^c, \*F\overline{\+\Lambda}(s_f)^c]$ corresponds to the omitted variables, or \textit{complements}, of $\*W(s_w)$ and $\*F\overline{\+\Lambda}(s_f)$, because we identify $\*F$ up to a linear transformation. The non-zero vector $\+\eta=[\+\theta_2',\+\gamma_2']'\in \mathbb{R}^{(s_w^0-s_w)+(s_f^0-s_f)}$ represents their respective coefficients with $\+\gamma_2$ defined in Assumption 6. This intuition continues to hold for sub-cases if we let $\mathcal{S}_w=\mathcal{S}_w^0$ and $\mathcal{S}_f\subset\mathcal{S}_w^0$ and vice versa.  \\

\noindent Part (b) explores the overspecification. Importantly, this case reveals why $p_{NT,j}$ for $j\in \{w,f \}$ must depend on both $N$ and $T$. Notice that $\*F=\widehat{\*F}(s_f^0)\overline{\+\Lambda}^{-1}(s_f^0)-\overline{\*E}(s_f^0)\overline{\+\Lambda}^{-1}(s_f^0)$ is the solution for $\*F$ under $s_f=s_f^0$. Therefore, both true $\*W$ and $\widehat{\*F}(s_f^0)\overline{\+\Lambda}^{-1}(s_f^0)$ are projected out inside $\widehat{\sigma}^2(\sW,\sF)$ and $\widehat{\sigma}^2(s_w^0,s_f^0)$, and only the approximation error remains. Next, we let $\*u(s_f^0)=\*u-\overline{\*E}(s_f^0)\overline{\+\Lambda}^{-1}(s_f^0)\+\beta$, which contains the forecast error and the factor approximation error. Also, let $\*F^0(s_f)=[\*F, \*0_{(T-h)\times (s_f-s_f^0)}]$, which corresponds to the \textit{true} factors under $s_f>s_f^0$. In our Supplementary material, we demonstrate that 
\begin{align}
    \widehat{\sigma}^2(\sW,\sF) -\widehat{\sigma}^2(s_w^0,s_f^0)&=T^{-1}\*u(s_f^0)'\*P_{\*M_{\*Z}\*W(s_w^0)^c} \*u(s_f^0)\notag\\
    &+ T^{-1}\*u(s_f^0)'\left(\*M_{[\*W(s_w), \*F^0(s_f)]}-\*M_{\widehat{\*Z}(s_w,s_f)}\right)\*u(s_f^0) + o_p(C_{N,T}^{-2}),
\end{align}
where the $o_p(C_{N,T}^{-2})$ term summarizes components of the lower order. Clearly, the first term reveals that the factor estimation error interacts with the (orthogonalized) excess observed regressors, or the \textit{complement} of $\*W(s_w^0)=\*W$ (since $s_w>s_w^0$). The second corresponds to a typical expression found when exploring asymptotics of CA-based estimators when $s_f>s_f^0$ (see \citealp{krs2017}). In this case, it follows how well $\widehat{\*F}(s_f)$ approximates $\*F^0(s_f)$ conditionally on $\*W(s_w)$. Both terms converge to zero at the rate $O_p(C_{N,T}^{-2})$, which dictates the properties of our penalties. The result continues to hold for sub-cases if we allow $\mathcal{S}_w=\mathcal{S}_w^0$ and $\mathcal{S}_f^0\subset \mathcal{S}_f$ or vice versa. \\

\noindent Part (c) investigates the mixed cases with strict containment, where one set of selected variables is underspecified, while another is overspecified. Naturally, given (a) and (b) of Proposition 1, underspecification dominates, as the terms originating from overspecification are negligible. Theorem 1 below makes use of Proposition 1 to establish the consistency of IC. \\

\noindent \textbf{Theorem 1.} \textit{Let the conditions of Proposition 1 hold, and penalties $p_{NT,j}$ for $j\in \{w, f\}$ be such that $T^{-1}p_{NT,j}\to 0$ and $T^{-1}C_{N,T}^2p_{NT,j}\to \infty$. Then
\begin{align*}
    \mathbb{P}\left(\widehat{\mathcal{S}}_w=\mathcal{S}_w^0,\hspace{2mm}  \widehat{\mathcal{S}}_f= \mathcal{S}_f^0\right)\to 1
\end{align*}
as $(N,T)\to \infty$}. \\

\noindent Theorem 1 ensures that $\mathbb{P}\left(\mathrm{IC}(s_w,s_f)-\mathrm{IC}(s_w^0,s_f^0)<0 \right)\to 0$ whenever we have underspecification, overspecification, or a mixture thereof, thus $\mathcal{S}_w^0$ and $\mathcal{S}_f^0$ effectively minimize IC. To gauge intuition about this result, consider $\mathcal{S}_w^0\subset \mathcal{S}_w$ and $\mathcal{S}_f^0\subset \mathcal{S}_f$, then 
\begin{align}
    \mathbb{P}\left(\mathrm{IC}(s_w,s_f)-\mathrm{IC}(s_w^0,s_f^0)<0\right)=  \mathbb{P}\left(T^{-1}C_{N,T}^2\left[\mathrm{IC}(s_w,s_f)-\mathrm{IC}(s_w^0,s_f^0)\right]<0\right)\to 1,
\end{align}
since $T^{-1}C_{N,T}^2p_{NT,j}(s_j-s_j^0)\to \infty$ for $j\in \{w,f \}$, while by the Continuous Mapping Theorem (CMT),
\begin{align*}
    (T^{-1}C_{N,T}^2)\frac{T}{2}\log\left(1+\frac{\widehat{\sigma}^2(\sW,\sF) -\widehat{\sigma}^2(s_w^0,s_f^0)}{\widehat{\sigma}^2(s_w^0,s_f^0)} \right)=O_p(1).
\end{align*}
Next, consider any underspecification case from (a) or (c) in Proposition 1. Then 
\begin{align}
     \mathbb{P}\left(\mathrm{IC}(s_w,s_f)-\mathrm{IC}(s_w^0,s_f^0)<0\right)=  \mathbb{P}\left(T^{-1}\left[\mathrm{IC}(s_w,s_f)-\mathrm{IC}(s_w^0,s_f^0)\right]<0\right)\to 1,
\end{align}
since $T^{-1}p_{NT,j}(s_j-s_j^0)\to 0$ for $j\in \{w,f \}$, irrespective of the sign. Moreover, by the CMT, as $(N,T)\to \infty$,
\begin{align*}
(T^{-1})\frac{T}{2}\log\left(1+\frac{\widehat{\sigma}^2(\sW,\sF) -\widehat{\sigma}^2(s_w^0,s_f^0)}{\widehat{\sigma}^2(s_w^0,s_f^0)} \right)\to_p\frac{1}{2}\log\left(1+\frac{c}{\sigma^2} \right)>0
\end{align*}
for $c>0$. Overall, Theorem 1 transfers the results in \cite{mw2023} and \cite{dest2024} to the forecast setting, and also generalizes them by ensuring consistent joint selection from \textit{both} sets of variables. 
\subsection{
Non-Unique $\mathcal{S}_f^0$}
\noindent Proposition 1, and thus Theorem 1, work under the assumption that $\mathcal{S}_f^0$ is unique. Although $\mathcal{S}_w^0$ is unique by construction, we can have several index sets that ensure $\mathrm{rk}(\overline{\+\Lambda}(s_f^0))=s_f^0$. Similarly, to \cite{mw2023}, we can demonstrate that under non-uniqueness, IC works in 2 steps. Firstly, conditionally on $\mathcal{S}_w^0$, it eliminates all index sets that violate the rank condition. Next, it picks $\widehat{\mathcal{S}}_f$ that is consistent for $\mathcal{S}_f^*$, which produces the smallest MSFE relative to other index sets that satisfy $\mathrm{rk}(\overline{\+\Lambda}(s_f^0))=s_f^0$. Proposition 2 gives this result. \\

\noindent \textbf{Proposition 2}.  \textit{Let Assumptions 1 - 6 hold, with a requirement of $\sqrt{T}N^{-1}$ and $NT^{-1}\to 0$. Then, conditionally on $\mathcal{S}_w^0$,} 
\begin{align*}
    \mathbb{P}\left( \widehat{\mathcal{S}}_f=\mathcal{S}_f^*\right)\to 1,
\end{align*}
\textit{as $(N,T)\to \infty$}.\\

\noindent Because the issue of non-uniqueness concerns only CAs, when analyzing this result, we assume that the observed regressors are selected correctly. Note that Proposition 2 requires $\sqrt{T}<N<T$. A comment about this restriction is in order. Firstly, for particular constant $c>0$ and $b_{N,T}$ derived in the Supplementary material, we have 
\begin{align}\label{nonuniqueness_exp}
    N\left[\widehat{\sigma}^2(\sW^0,\sF^0) -\widehat{\sigma}^2(s_w^0,s_f^*)\right]=c+\sqrt{\frac{N}{T}}b_{N,T}+No_p(C_{N,T}^{-2}).
\end{align}
The need to scale by $N$ reveals that uniqueness is only a second order asymptotic issue. Here, only $\sqrt{T}N^{-1}\to 0$ and $\sqrt{N}T^{-1}\to 0$ would be enough to demonstrate that $No_p(C_{N,T}^{-2})=o_p(1)$.\footnote{We would like to point out that the same restrictions are implied in \cite{mw2023} when non-uniqueness is discussed. However, they are disregarded in that study.} However, $b_{N,T}$ converges in distribution to a normal variable, so the middle term on the right-hand side of (\ref{nonuniqueness_exp}) remains $O_p(1)$, unless $NT^{-1}\to 0$. Notably, $b_{N,T}=0$ in \cite{mw2023} or \cite{dest2024}. It is specific to the forecasting setting, where the forecast error $u_{t+h}$ governs its limiting behavior. If the conditions on $N$ and $T$ rates are satisfied, we obtain 
\begin{align}
    \mathbb{P}\left(\mathrm{IC}(s_w^0,s_f^0)-\mathrm{IC}(s_w^0,s_f^*)<0\right)= \mathbb{P}\left(N\left[\mathrm{IC}(s_w^0,s_f^0)-\mathrm{IC}(s_w^0,s_f^*)\right]<0\right)\to 0,
\end{align}
because $N\left[\widehat{\sigma}^2(\sW^0,\sF^0) -\widehat{\sigma}^2(s_w^0,s_f^*)\right]\to_p c>0$ as $(N,T)\to \infty$, and $(s_f^0-s_f^*)p_{NT,f}=0$ automatically. Therefore, the identification of  $\*F$ only up to a linear transformation still allows us to select the optimal combination among the feasible candidates.   \\

\noindent \textbf{Remark 3}. \textit{Although we do not require strict stationarity of the factors, our main results are based on the assumption that $T^{-1}\*F'\*F\to_p \+\Sigma_{\*F\*F}$ is a constant positive definite matrix. It is beyond the scope of this study, but we conjecture that deviations from this assumption are possible based on the arguments in \cite{ditzen2026selection}. They conclude that IC is still consistent under mildly integrated factors (see e.g. \citealp{magdalinos2009limit}), but a larger $T$ relative to stationary case is required in practice. This is because more persistent and more volatile factors also influence their approximation error, thus locating the minimum of the objective function is more difficult in small samples}.\\

\noindent \textbf{Remark 4.} \textit{A notion of weaker loadings is important in the factor literature (see e.g. \citealp{reese2018estimation} or \citealp{bai2023approximate}). In our setting, it means that CAs of certain loadings converge to a zero matrix, and the respective factors cannot be identified from CAs (the so called ``non-mean'' factors, as described in \citealp{juodis2021robustness}). Our Assumption 5 generally prevents this to ensure consistent selection in Theorem 1. However,  if we let $ \*F=[\*F^*, (\*F^*)^c ]$ ($s_f^0<r$) as in Remark 1, it is only necessary to identify $\*F^*$ (the mean factors) to forecast $\*y$. Therefore, the rank condition in Assumption 5 can be refined to hold for the loadings on the relevant factors only. In the Supplement, we experiment with additional simulations, where it is clear that the presence of ``non-mean'' factors does not interfere with Theorem 1, if they are not needed to forecast $\*y$, as should be the case.}

\section{ Monte Carlo Simulations} In total, we explore nine simulation experiments, all of which are reported in the Supplement (Experiment (1) - Experiment (9)). They range from a baseline scenario without serial or cross-sectional dependence to designs with fat tails, heteroskedasticity, a break in the loadings, and a violation of the rank condition (Assumption 5). In addition, we attempt different forecast horizons: $h\in \{2,4,6 \}$, where $u_t$ is an $MA(h-1)$ process. In this section, we deliberately focus on $h=1$ and Experiment (3). It has the strongest serial and cross-sectional dependence in the idiosyncratic errors and stress-tests our assumptions well. The key insights from the discussion below carry over to longer forecast horizons, where the the performance improves with larger $T$ which accounts for serially correlated forecast errors. We also experiment with blocks of unequal size, which is the case in practice.

\subsection{Design}

The outcome follows an ARX(1) process and depends on $s_w^0=2$ relevant observed predictors out of $k=4$ candidates, $\Wtot=(y_t,w_{1,t},w_{2,t},w_{3,t})'$. It also depends on $\*f_t^*=(f_{1,t},f_{2,t})'$ ($s_f^0=2$) relevant factors out of $r=4$ factors in total, which is a reaction to Remark 1 and potentially only a subset of factors that are relevant to forecast $y_t$. We let $h=1$, and $\+\theta=(\theta_1,\theta_2)'=(0.5, 1)'$ and $\+\beta=(\beta_1,\beta_2)'=(1,1)'$:
\begin{align}
  &y_{t+1} = 0.5\, y_t + w_{1,t} + f_{1,t}+f_{2,t} + u_{t+1}, \qquad u_t\sim\mathcal{N}(0,1), \label{eq:mc_y}\\
  &\*x_{i,t} = \+\Lambda_{i}'\*f_t + \*e_{i,t}, \qquad \+\Lambda_{i} = \mathbb{I}_{r\times m} + \+\eta_i, \label{eq:mc_x}\\
  &\*f_t = \rho\, \*f_{t-1} + \sqrt{1-\rho^2}\,\*v_t, \qquad \*v_t\sim\mathcal{N}(\*0_{r\times 1},\mathbb{I}_{r\times r}), \quad \rho=0.4, \label{eq:mc_f}
\end{align}
where the elements of $\+\eta_i$ are independently distributed as $\mathcal{N}(0,0.25)$. We consider $m=4$ blocks. The identity matrix in the loadings ensures that the first block primarily loads on the first factor, the second block on the second factor, and so on, so we can assess whether the correct factor proxies are selected. The regressors $(w_{1,t},w_{2,t},w_{3,t})'$ are drawn i.i.d.\ over time from $\mathcal{N}(\*0_{3\times1},\+\Sigma_w)$, where $\+\Sigma_w$ has unit diagonal and off-diagonal elements equal to $0.2$. The first 50 observations are discarded as burn-in. The idiosyncratic errors are
\begin{align}
  \*e_{i,t} = \delta_i\, \*e_{i,t-1} + \sqrt{1-\delta_i^2}\;\*g_{i,t}, \qquad
  \*g_{i,t} = \+\epsilon_{i,t} + \sum_{k=1}^{5}\alpha\big(\+\epsilon_{i-k,t}+\+\epsilon_{i+k,t}\big), \label{eq:mc_e}
\end{align}
where $\delta_i$ captures serial correlation and $\alpha$ cross-sectional correlation of spatial type. In Experiment~(3), $\delta_i\sim\mathcal{U}(0.6,1.0)$ (strong serial dependence) and $\alpha=0.4$, the largest values considered across all experiments. Further, $\+\epsilon_{i,t}\sim\mathcal{N}(\*0_{m\times 1},\+\Sigma_{\epsilon\epsilon,i})$, where $\+\Sigma_{\epsilon\epsilon,i}$ is diagonal with non-zero elements drawn from $\mathcal{U}(0.5,1.5)$.\\

\noindent We consider three specific penalties which result in three criteria discussed in Section 2: BICM, HQICM, and ICM presented in (\ref{BICM}), (\ref{HQCIM}) and (\ref{ICM}), respectively. All of them satisfy the consistency conditions of Theorem 1. All penalties are scaled by $(1+TN^{-1})$, which reflects the idea that the factor estimation error affects the selection of both sets of variables. BICM and ICM share the same factor penalty and differ only in the predictor penalty, whereas HQICM uses iterated logarithm terms for both. We set $T\in\{20,50,100,200,500,800\}$ and $N\in\{20,50,100,200\}$ and run $R=1{,}000$ replications. The minimisation is done by grid search over all $2^{m+k}-1$ subsets of factor and predictor candidates, excluding the empty set.\\

\noindent We report two measures. The first is the average number of selected CAs and observed predictors across replications (Table~\ref{tab:mc_dgp3_number}). The second is the average recovery of the relevant factor space. Following \citet{tw2025}, it measures how well the space spanned by the selected factor proxies, $\widehat{\*F}(s_f)$, recovers the space spanned by the relevant true factors, $\*F^*=\*F\*Q_{f}^0=\*F(s_f^0)$ for a selector matrix $\*Q_f^0\in \mathbb{R}^{r\times s_f^0}$:
\begin{align}
    \mathbb{S}_{\widehat{\*F}(s_f), \*F(s_f^0)}
    = \frac{1}{s_f^0}\,
    \mathrm{tr}\Big[
    \big(\*F(s_f^0)'\*F(s_f^0)\big)^{-1}
    \*F(s_f^0)'\widehat{\*F}(s_f)
    \big(\widehat{\*F}(s_f)'\widehat{\*F}(s_f)\big)^{-1}
    \widehat{\*F}(s_f)'\*F(s_f^0)
    \Big]. \label{eq:mc_SF}
\end{align}
The statistic takes values between zero and one, with larger values indicating better recovery of the relevant factor space (Table~\ref{tab:mc_dgp3_S}). It equals one whenever the space spanned by $\*F(s_f^0)$ is contained in the space spanned by $\widehat{\*F}(s_f)$. If $s_f=s_f^0$, a value of one therefore implies that the two factor spaces coincide. Good factor-space approximation does not necessarily imply good model selection, however. A criterion may obtain a value close to one by selecting the relevant CAs \textit{together} with irrelevant ones. The two measures should therefore be read jointly: the number of selected CAs shows whether high values of $\mathbb{S}$ are achieved through over-selection or correct selection. \\

\noindent One also needs to be cautious, as $\mathbb{S}$ is a noisy measure. Since it is computed relative to the \textit{true} factors, it can be lower than 1 even if exactly the relevant CAs are selected. In Experiment (3), this is driven by the cross-sectional correlation in the idiosyncratic errors. With $\beta=0.4$, each $\+\epsilon_{i,t}$ also enters the errors of its ten nearest neighbours, and hence enters the block average with a total weight of $1+10\beta=5$. The variance of the idiosyncratic component of the CA of block $j$ is therefore approximately 25 times larger than under independence, so a block of $N_j$ series carries roughly as much information as $N_j/25$.

\subsection{Results: Equal Blocks}

\paragraph{Overall pattern.} Strong serial and cross-sectional dependence makes selection more difficult when $N$ is small. For $N\geq 50$ and $T\geq 200$, all three criteria select, on average, between 2.00 and 2.07 CAs and exactly two predictors (Table~\ref{tab:mc_dgp3_number}). With $N=20$, all criteria select fewer than two CAs on average, between 1.2 and 1.8 even at $T=800$. In Table~\ref{tab:mc_dgp3_S}, $\mathbb{S}$ hardly changes with $T$ beyond $T=100$ for given $N$, at about $0.47$, $0.71$, $0.83$ and $0.90$ for $N=20,50,100,200$. For $N\geq 50$ and large $T$, the average number of selected CAs is close to two. The lower values of $\mathbb{S}$ there are therefore not the result of over- or under-selection, but due to the non-ideal approximation of the factor space under Experiment (3) as discussed in the description of measure $\mathbb{S}$. Experiment (1) in the Supplement shows values of approximately 0.9 or above for different $N$.

\paragraph{BICM.} BICM is the least stable criterion when $N$ is small relative to $T$. Here the term $1+TN^{-1}$ leads to under-selection, particularly of the predictors. With $N=20$, it selects on average between 1.0 and 1.2 CAs for all $T$. Its average number of selected predictors falls from $0.64$ at $T=20$ to $0.02$ at $T=800$. For $N\geq 50$ and $T\geq 100$, BICM and ICM give almost identical results. With $T=20$ and $N\geq 50$, BICM selects on average only 1.28--1.69 predictors.\footnote{A reason for the evident underselection is the condition $T^{-1}p_{NT,j}\to 0$ for $j=w$ in the Theorem 1. In fact, this condition requires a mild growth restriction on $N$ vs. $T$ for the BICM criterion. Considering its penalty for the observed regressors $p_{NT,w} = \log(T) \left(1 + TN^{-1}\right)$, we have $T^{-1}p_{NT,w} \asymp \log(T) / N$ if $N \ll T$, so the condition requires $ \log(T) / N \to 0$. HQICM carries the same type of restriction with $\log \log(T)$ instead of $\log(T)$. However, as evident in Table \ref{tab:mc_dgp3_number}, this is negligible in practice for the latter criterion. This restriction is not the case for ICM as both penalties rely on $\log(C_{N,T}^2)$, which satisfies the condition automatically.}

\paragraph{HQICM.} For $N=20$, HQICM selects the most CAs among the three criteria (up to 1.78) and attains the highest $\mathbb{S}$ for every $T$. Its average number of selected predictors, however, stays at about 1.7 for $T\geq 200$. For $N\geq 100$ and $T=20$, HQICM over-selects CAs (2.29 and 2.39 for $N=100$ and $N=200$). In these cells its slightly higher $\mathbb{S}$ reflects the inclusion of irrelevant CAs, as discussed above. The over-selection decreases as $T$ grows.

\paragraph{ICM.} ICM is the only criterion whose average number of selected predictors equals two in every configuration with $T\geq 200$, including $N=20$. Its average number of selected CAs approaches two once $N\geq 50$. For $N=20$, it under-selects CAs (1.1--1.7), and its $\mathbb{S}$ lies between those of BICM and HQICM. For small $T$, ICM selects slightly more than two predictors on average (e.g.\ 2.11 and 2.17 at $T=20$ for $N=100$ and $N=200$). Overall, ICM shows the most stable performance, closely followed by HQICM. BICM performs well when $N$ is sufficiently large but is less stable when $N$ is small relative to $T$.

\begin{table}[H]
\centering
\begin{threeparttable}
\caption{Average number of selected cross-sectional averages (CAs) and observed predictors in Experiment~(3).}
\label{tab:mc_dgp3_number}
\renewcommand{\arraystretch}{0.82}
\small
\begin{tabular*}{0.90\textwidth}{@{\extracolsep{\fill}}cccccccc}
\toprule
 & & \multicolumn{3}{c}{\textbf{Number of CAs}} & \multicolumn{3}{c}{\textbf{Number of predictors}} \\
\cmidrule(lr){3-5}\cmidrule(lr){6-8}
$N$ & $T$ & BICM & HQICM & ICM & BICM & HQICM & ICM \\
\midrule
\multirow{6}{*}{20}
 & 20  & 1.127 & 1.441 & 1.095 & 0.640 & 1.080 & 1.560 \\
 & 50  & 1.034 & 1.381 & 1.142 & 0.630 & 1.290 & 1.860 \\
 & 100 & 1.067 & 1.528 & 1.368 & 0.530 & 1.530 & 1.980 \\
 & 200 & 1.004 & 1.638 & 1.461 & 0.350 & 1.690 & 2.000 \\
 & 500 & 1.133 & 1.762 & 1.666 & 0.090 & 1.720 & 2.000 \\
 & 800 & 1.210 & 1.775 & 1.712 & 0.020 & 1.710 & 2.000 \\
\midrule
\multirow{6}{*}{50}
 & 20  & 1.688 & 2.025 & 1.752 & 1.280 & 1.660 & 1.960 \\
 & 50  & 1.815 & 2.038 & 1.874 & 1.780 & 1.950 & 2.000 \\
 & 100 & 1.979 & 2.053 & 1.989 & 1.960 & 2.000 & 2.010 \\
 & 200 & 2.004 & 2.019 & 2.004 & 2.000 & 2.000 & 2.000 \\
 & 500 & 2.000 & 2.002 & 2.000 & 2.000 & 2.000 & 2.000 \\
 & 800 & 2.000 & 2.000 & 2.000 & 2.000 & 2.000 & 2.000 \\
\midrule
\multirow{6}{*}{100}
 & 20  & 2.017 & 2.289 & 2.080 & 1.540 & 1.850 & 2.110 \\
 & 50  & 2.064 & 2.188 & 2.067 & 1.970 & 2.010 & 2.050 \\
 & 100 & 2.021 & 2.072 & 2.021 & 2.000 & 2.000 & 2.000 \\
 & 200 & 2.008 & 2.042 & 2.008 & 2.000 & 2.000 & 2.000 \\
 & 500 & 2.000 & 2.012 & 2.000 & 2.000 & 2.000 & 2.000 \\
 & 800 & 2.001 & 2.010 & 2.001 & 2.000 & 2.000 & 2.000 \\
\midrule
\multirow{6}{*}{200}
 & 20  & 2.144 & 2.393 & 2.192 & 1.690 & 1.980 & 2.170 \\
 & 50  & 2.147 & 2.270 & 2.148 & 2.000 & 2.030 & 2.090 \\
 & 100 & 2.058 & 2.142 & 2.058 & 2.000 & 2.010 & 2.020 \\
 & 200 & 2.017 & 2.070 & 2.017 & 2.000 & 2.000 & 2.000 \\
 & 500 & 2.007 & 2.035 & 2.007 & 2.000 & 2.000 & 2.000 \\
 & 800 & 2.003 & 2.013 & 2.003 & 2.000 & 2.000 & 2.000 \\
\bottomrule
\end{tabular*}
\begin{tablenotes}
\item \scriptsize \textit{Notes}: Averages over 1,000 Monte Carlo replications of Experiment~(3), with $\delta_i\sim\mathcal{U}(0.6,1.0)$, $\beta=0.4$ and $\rho=0.4$. There are $m=4$ candidate CAs and $k=4$ candidate observed predictors; the true numbers are $s_f^0=s_w^0=2$.
\end{tablenotes}
\end{threeparttable}
\end{table}

\begin{table}[H]
\centering
\begin{threeparttable}
\caption{Average recovery of the relevant factor space, $\mathbb{S}_{\widehat{\*F}(s_f),\*F(s_f^0)}$, in Experiment~(3).}
\label{tab:mc_dgp3_S}
\renewcommand{\arraystretch}{0.82}
\small
\begin{tabular*}{0.90\textwidth}{@{\extracolsep{\fill}}ccccc|ccccc}
\toprule
$N$ & $T$ & BICM & HQICM & ICM & $N$ & $T$ & BICM & HQICM & ICM \\
\midrule
\multirow{6}{*}{20}
 & 20  & 0.312 & 0.390 & 0.322 & \multirow{6}{*}{100} & 20  & 0.726 & 0.778 & 0.745 \\
 & 50  & 0.303 & 0.396 & 0.347 & & 50  & 0.827 & 0.835 & 0.828 \\
 & 100 & 0.312 & 0.437 & 0.398 & & 100 & 0.830 & 0.831 & 0.830 \\
 & 200 & 0.289 & 0.455 & 0.412 & & 200 & 0.830 & 0.830 & 0.830 \\
 & 500 & 0.316 & 0.478 & 0.455 & & 500 & 0.826 & 0.826 & 0.826 \\
 & 800 & 0.332 & 0.477 & 0.462 & & 800 & 0.824 & 0.824 & 0.824 \\
\midrule
\multirow{6}{*}{50}
 & 20  & 0.559 & 0.633 & 0.584 & \multirow{6}{*}{200} & 20  & 0.821 & 0.863 & 0.837 \\
 & 50  & 0.657 & 0.708 & 0.676 & & 50  & 0.907 & 0.909 & 0.907 \\
 & 100 & 0.709 & 0.719 & 0.711 & & 100 & 0.907 & 0.907 & 0.907 \\
 & 200 & 0.717 & 0.717 & 0.717 & & 200 & 0.904 & 0.904 & 0.904 \\
 & 500 & 0.714 & 0.714 & 0.714 & & 500 & 0.903 & 0.903 & 0.903 \\
 & 800 & 0.710 & 0.710 & 0.710 & & 800 & 0.903 & 0.903 & 0.903 \\
\bottomrule
\end{tabular*}
\begin{tablenotes}
\item \scriptsize \textit{Notes}: Averages over 1,000 Monte Carlo replications of the statistic in Equation~\eqref{eq:mc_SF}, based on the CAs selected by each criterion. The true number of factors is 2 out of 4. Larger values indicate better recovery of the relevant factor space.
\end{tablenotes}
\end{threeparttable}
\end{table}
\subsection{Results: Unequal Blocks}
In empirical applications, data sets such as EA-MD-QD or FRED-MD-QD typically cannot be partitioned into equally sized blocks. Theoretically, this is not an issue, since we only need to re-define $\widehat{\*F}$ as a matrix of block-specific averages (see e.g. \citealp{stauwest2022tests}, and \citealp{ludvigson2011factor}). Thus, we also consider Experiment (3) with $m=4$ blocks of sizes $N_1=0.5\overline N$, $N_2=0.75\overline N$, $N_3=1.25\overline N$ and $N_4=1.5\overline N$, where $\overline N\in\{20,50,100,200\}$ is the average block size. This gives $\{N_1,N_2,N_3,N_4\}$ equal to $\{10,15,25,30\}$, $\{25,38,62,75\}$, $\{50,75,125,150\}$ and $\{100,150,250,300\}$, respectively. The CAs are $\overline{x}_{j,t}=N_j^{-1}\sum_{i=1}^{N_j}x_{ij,t}$, $N$ is replaced by $\overline N$ in the criteria, and all other settings are unchanged. Note that the two relevant factors load primarily on the first two blocks, which are now the two smallest. The results are reported in Tables~\ref{tab:mc_dgp3_uneven_number} and \ref{tab:mc_dgp3_uneven_S}.

\paragraph{Overall pattern.} For $\overline N\geq 50$ and $T\geq 200$, all three criteria select, on average, between 1.98 and 2.08 CAs and between 1.99 and 2.00 predictors (Table~\ref{tab:mc_dgp3_uneven_number}). With $\overline N=20$, all criteria select fewer than two CAs on average, between 0.81 and 1.31 across all $T$. In Table~\ref{tab:mc_dgp3_uneven_S}, $\mathbb{S}$ hardly changes with $T$ beyond $T=200$ for $\overline N\geq 50$, at about $0.61$, $0.75$ and $0.85$ for $\overline N=50,100,200$. For $\overline N=20$, it stays below $0.33$ for all criteria and all $T$. For $\overline N\geq 50$ and large $T$, the average number of selected CAs is close to two. The lower values of $\mathbb{S}$ there are therefore not the result of over- or under-selection. Generally, the values of both measures are considerably lower than in the Supplement, where we consider unequally sized blocks in Experiment~(1). There, $\mathbb{S}$ reaches about $0.89$, $0.95$, $0.98$ and $0.99$ for $\overline N=20,50,100,200$. Unsurprisingly, the difference stems from the strong serial and cross-sectional correlation in the idiosyncratic errors in Experiment (3). With unequal blocks, the effect is more severe, since the factors are proxied by the two smallest blocks.

\paragraph{BICM.} BICM is again the least stable criterion when $\overline N$ is small relative to $T$. With $\overline N=20$, it selects on average between 0.81 and 1.02 CAs, and its average number of selected predictors falls from $0.63$ at $T=20$ to $0.03$ at $T=800$. For $\overline N\geq 50$ and $T\geq 200$, BICM and ICM give almost identical results. With $T=20$ and $\overline N\geq 50$, BICM selects on average only 1.19--1.68 predictors.

\paragraph{HQICM.} For $\overline N=20$, HQICM selects the most CAs among the three criteria (1.13--1.31) and attains the highest $\mathbb{S}$ for every $T$. Its average number of selected predictors, however, stays between 1.38 and 1.47 for $T\geq 200$. For $\overline N\geq 100$ and $T=20$, HQICM over-selects CAs (2.23 and 2.29 for $\overline N=100$ and $\overline N=200$). In these cells its slightly higher $\mathbb{S}$ reflects the inclusion of irrelevant CAs. The over-selection decreases as $T$ grows, but for $\overline N=200$ it is still visible at $T=800$ (2.03).

\paragraph{ICM.} ICM is the only criterion whose average number of selected predictors is essentially two (1.99--2.00) in every configuration with $T\geq 200$, including $\overline N=20$. Its average number of selected CAs approaches two once $\overline N\geq 50$ and $T\geq 200$. For $\overline N=20$, it under-selects CAs (0.84--1.07), and for $T\geq 50$ its $\mathbb{S}$ lies between those of BICM and HQICM. For small $T$, ICM selects slightly more than two predictors on average (e.g.\ 2.13 and 2.17 at $T=20$ for $\overline N=100$ and $\overline N=200$). Overall, the ranking of the criteria is the same as with equally sized blocks: ICM shows the most stable performance, closely followed by HQICM, whereas BICM performs well when $\overline N$ is sufficiently large but is less stable when $\overline N$ is small relative to $T$.

\begin{table}[H]
\centering
\begin{threeparttable}
\caption{Average number of selected cross-sectional averages (CAs) and observed predictors in Experiment~(3) with unequally sized blocks.}
\label{tab:mc_dgp3_uneven_number}
\renewcommand{\arraystretch}{0.82}
\small
\begin{tabular*}{0.90\textwidth}{@{\extracolsep{\fill}}cccccccc}
\toprule
 & & \multicolumn{3}{c}{\textbf{Number of CAs}} & \multicolumn{3}{c}{\textbf{Number of predictors}} \\
\cmidrule(lr){3-5}\cmidrule(lr){6-8}
$\overline N$ & $T$ & BICM & HQICM & ICM & BICM & HQICM & ICM \\
\midrule
\multirow{6}{*}{20}
 & 20  & 1.014 & 1.307 & 0.932 & 0.630 & 1.050 & 1.529 \\
 & 50  & 0.883 & 1.164 & 0.841 & 0.538 & 1.276 & 1.838 \\
 & 100 & 0.809 & 1.129 & 0.906 & 0.502 & 1.390 & 1.946 \\
 & 200 & 0.806 & 1.227 & 0.970 & 0.400 & 1.474 & 1.994 \\
 & 500 & 0.917 & 1.209 & 1.021 & 0.150 & 1.422 & 2.000 \\
 & 800 & 1.021 & 1.184 & 1.066 & 0.033 & 1.385 & 2.000 \\
\midrule
\multirow{6}{*}{50}
 & 20  & 1.563 & 1.916 & 1.613 & 1.191 & 1.582 & 1.899 \\
 & 50  & 1.634 & 1.921 & 1.699 & 1.656 & 1.904 & 1.974 \\
 & 100 & 1.856 & 1.999 & 1.885 & 1.920 & 1.994 & 2.001 \\
 & 200 & 1.983 & 2.015 & 1.984 & 1.989 & 2.000 & 2.000 \\
 & 500 & 2.000 & 2.001 & 2.000 & 2.000 & 2.000 & 2.000 \\
 & 800 & 2.000 & 2.000 & 2.000 & 2.000 & 2.000 & 2.000 \\
\midrule
\multirow{6}{*}{100}
 & 20  & 1.927 & 2.231 & 1.993 & 1.505 & 1.835 & 2.130 \\
 & 50  & 2.034 & 2.194 & 2.047 & 1.934 & 1.997 & 2.036 \\
 & 100 & 2.021 & 2.109 & 2.021 & 1.997 & 2.000 & 2.009 \\
 & 200 & 2.015 & 2.049 & 2.015 & 2.000 & 2.000 & 2.001 \\
 & 500 & 2.002 & 2.011 & 2.002 & 2.000 & 2.000 & 2.000 \\
 & 800 & 2.001 & 2.008 & 2.001 & 2.000 & 2.000 & 2.000 \\
\midrule
\multirow{6}{*}{200}
 & 20  & 2.085 & 2.293 & 2.108 & 1.682 & 1.929 & 2.168 \\
 & 50  & 2.130 & 2.245 & 2.131 & 1.991 & 2.024 & 2.065 \\
 & 100 & 2.056 & 2.160 & 2.057 & 2.000 & 2.006 & 2.021 \\
 & 200 & 2.022 & 2.077 & 2.022 & 2.000 & 2.001 & 2.001 \\
 & 500 & 2.009 & 2.047 & 2.009 & 2.000 & 2.000 & 2.000 \\
 & 800 & 2.002 & 2.030 & 2.002 & 2.000 & 2.000 & 2.000 \\
\bottomrule
\end{tabular*}
\begin{tablenotes}
\item \scriptsize \textit{Notes}: Averages over 1,000 Monte Carlo replications of Experiment~(3), with $\delta_i\sim\mathcal{U}(0.6,1.0)$, $\beta=0.4$ and $\rho=0.4$, and $m=4$ blocks of sizes $\{N_1,N_2,N_3,N_4\}=\{0.5\overline N,0.75\overline N,1.25\overline N,1.5\overline N\}$, i.e.\ $\{10,15,25,30\}$, $\{25,38,62,75\}$, $\{50,75,125,150\}$ and $\{100,150,250,300\}$ for $\overline N=20,50,100,200$. The criteria are evaluated with $N=\overline N$. There are $m=4$ candidate CAs and $k=4$ candidate observed predictors; the true numbers are $s_f^0=s_w^0=2$.
\end{tablenotes}
\end{threeparttable}
\end{table}

\begin{table}[H]
\centering
\begin{threeparttable}
\caption{Average recovery of the relevant factor space, $\mathbb{S}_{\widehat{\*F}(s_f),\*F(s_f^0)}$, in Experiment~(3) with unequally sized blocks.}
\label{tab:mc_dgp3_uneven_S}
\renewcommand{\arraystretch}{0.82}
\small
\begin{tabular*}{0.90\textwidth}{@{\extracolsep{\fill}}ccccc|ccccc}
\toprule
$\overline N$ & $T$ & BICM & HQICM & ICM & $\overline N$ & $T$ & BICM & HQICM & ICM \\
\midrule
\multirow{6}{*}{20}
 & 20  & 0.266 & 0.329 & 0.261 & \multirow{6}{*}{100} & 20  & 0.644 & 0.701 & 0.670 \\
 & 50  & 0.224 & 0.297 & 0.232 & & 50  & 0.740 & 0.757 & 0.744 \\
 & 100 & 0.206 & 0.287 & 0.239 & & 100 & 0.752 & 0.754 & 0.752 \\
 & 200 & 0.199 & 0.299 & 0.245 & & 200 & 0.750 & 0.750 & 0.750 \\
 & 500 & 0.217 & 0.284 & 0.245 & & 500 & 0.746 & 0.746 & 0.746 \\
 & 800 & 0.241 & 0.279 & 0.255 & & 800 & 0.744 & 0.744 & 0.744 \\
\midrule
\multirow{6}{*}{50}
 & 20  & 0.465 & 0.540 & 0.488 & \multirow{6}{*}{200} & 20  & 0.763 & 0.804 & 0.778 \\
 & 50  & 0.531 & 0.597 & 0.552 & & 50  & 0.857 & 0.860 & 0.857 \\
 & 100 & 0.584 & 0.613 & 0.592 & & 100 & 0.855 & 0.855 & 0.855 \\
 & 200 & 0.608 & 0.613 & 0.608 & & 200 & 0.851 & 0.852 & 0.851 \\
 & 500 & 0.611 & 0.611 & 0.611 & & 500 & 0.850 & 0.850 & 0.850 \\
 & 800 & 0.610 & 0.610 & 0.610 & & 800 & 0.850 & 0.850 & 0.850 \\
\bottomrule
\end{tabular*}
\begin{tablenotes}
\item \scriptsize \textit{Notes}: Averages over 1,000 Monte Carlo replications of the statistic in Equation~\eqref{eq:mc_SF}, based on the CAs selected by each criterion. Block sizes are as in Table~\ref{tab:mc_dgp3_uneven_number}. The true number of factors is 2 out of 4. Larger values indicate better recovery of the relevant factor space.
\end{tablenotes}
\end{threeparttable}
\end{table}
\section{Empirical Application}
In this section, we illustrate the empirical appeal of our proposed selection procedure using the novel EA-MD-QD dataset of \citet{BarigozziEtAl2024}, which is the European counterpart of FRED-MD-QD. The dataset is publicly available (see \citealp{BarigozziEtAl2024}), is continuously updated, and covers a broad range of macroeconomic indicators over an extended period of time. The goal of the exercise is two-fold. Firstly, we illustrate how the selection algorithm works in practice. Next, we compare forecast accuracy in terms of root mean squared forecast error (RMSFE) under the selection versus random walk and a naive model, where all available CAs and observed predictors are utilized. We also compare our results with PC-based forecasts.  \\

\noindent In the Supplement, we provide an equivalent analysis for the FRED dataset. To make the analyses comparable, we focus on the QD (quarterly) components of the datasets. We also provide detailed diagnostics, which show that the number of factors does not exceed the number of blocks in both datasets, and the temporal and cross-sectional correlation in the panel idiosyncratics is at most weak.


\subsection{Results }

\subsubsection{Data and Implementation} 

The EA-MD dataset encompasses the 10 major European economies, a European Area aggregate and stretches over 1136 monthly and quarterly series. Our analysis focuses on four major macro economic series as forecast targets: GDP, Inflation, Exchange Rates, and Share Prices at the the aggregate level since they capture common business cycle and monetary policy environments and are less receptive to country specific heterogeneity and noise.\\

\noindent At the aggregate euro-area level, the dataset includes 118 series, 47 monthly and 71 quarterly, beginning in 2000 and covering national accounts, labour markets, credit, prices, industrial activity, confidence indicators, financial markets and monetary aggregates. Following the detailed steps in  \cite{BarigozziEtAl2024},
and \cite{MoricoStauskas2026}, we transform the monthly data into quarterly, stationary data from 2000Q2–2025Q1, hence $T=100$. To avoid data leakage between selection of the obsered variables and cross-section averages, we split the sample into two parts, 75\%, from 2001Q2-2018Q2, for training purposes and the remaining series $25-h$ periods for testing. \\

\noindent In order to reduce the number of candidate sets of cross-section averages and observed series, we proceed in two steps. First the number of blocks is reduced to 8.\footnote{The blocks "Exchange Rates", "Interest Rates", "Monetary Aggregates" and "Others" have between 2 and 3 series and were merged into one containing 10 series in total, so our dataset consists of 8 rather than 11 blocks.} Then we pre-select one candidate series from each block following \cite{alvarez2016aggregate} to construct $\Wtot$. For each block we calculate the average of the absolute within-block correlation for each variable. The variable with the highest average is then selected to be part of the candidate set. Let us denote the set of variables of the $g$-th block as $\mathcal{C}_g$, $\*w_i=(w_{i,1},...w_{i,T})'$ the $i$-th variable, and $T^{-1}\+\iota_T'\*w_i=\overline{w}_i$. Then the candidates are selected as:

\begin{align}
  &i_g^*=\arg\max_{i\in C_g}
\frac{1}{|C_g|-1}\sum_{\substack{j\in C_g\\j\ne i}}
|\widehat{\operatorname{Corr}}(w_{i,t},w_{j,t})|,\\
& \widehat{\operatorname{Corr}}(w_{i,t},w_{j,t})=\frac{\frac{1}{T}\sum_{t=1}^Tw_{i,t}w_{j,t}-\overline{w}_i\times \overline{w}_j}{\sqrt{\frac{1}{T}\sum_{t=1}^T(w_{i,t}-\overline{w}_i)^2}\times \sqrt{\frac{1}{T}\sum_{t=1}^T(w_{j,t}-\overline{w}_j)^2}}
\end{align}

\noindent The candidate set of observables is further extended by a constant, $\+\iota_T$ and the contemporaneous value of the target series and the first two lags:
\begin{align}
    \Wtot &= [i^*_1,...,i^*_G,\*y,\*y_{-1},\*y_{-2},\+\iota_T].
\end{align}
\noindent  Table \ref{tab:EmpApp1:Candidates} gives an overview of the pre-selected series for each of the four target variables. The candidate set spanning the factors contain either the 8 block specific cross-section averages or the first 8 Principal Components obtained from all 118 series.


    \begin{table}[htbp]
    \centering
    \caption{Candidate variables for euro-area forecasting}
    \label{tab:EmpApp1:Candidates}
\small
\setlength{\tabcolsep}{5pt}
\renewcommand{\arraystretch}{1.15}

\begin{tabularx}{\textwidth}{%
    >{\raggedright\arraybackslash}X
    c
    l
    l}
\toprule
Block & No. of series & Representative & Mean correlation \\
\midrule
1. Confidence Indicators
& 8 & \texttt{ESENTIX} & 0.848 \\
2. Credit Aggregates
& 26 & \texttt{TASSLLN} & 0.313 \\
3. Industrial Production and Turnover
& 14 & \texttt{TRNMN} & 0.829 \\
4. Labor Costs
& 8 & \texttt{ULCIN} & 0.550 \\
5. Labor Market Indicators
& 21 & \texttt{TEMP} & 0.621 \\
6. National Accounts
& 17
& \texttt{AHFCE}\textsuperscript{G},
  \texttt{GDP}\textsuperscript{I,E,S}
& 0.633, 0.685 \\
7. Other, Financial and Monetary Indicators
& 10
& \texttt{M1}
& 0.369\textsuperscript{G,I}, 0.401\textsuperscript{E},
  0.408\textsuperscript{S} \\
8. Prices
& 14
& \texttt{HICPOV}\textsuperscript{G,E,S},
  \texttt{HICPG}\textsuperscript{I}
& 0.697, 0.659 \\
\midrule
\textbf{Total} & \textbf{118} & \textbf{8 per target} & \\
\bottomrule
\end{tabularx}

\medskip
\begin{minipage}{\textwidth}
\footnotesize
\textit{Notes:} Following \cite{alvarez2016aggregate}, we select the variable with the highest average within-block correlation
with the remaining variables in the same block. Target variables are excluded from within-block correlations. Superscripts G, I, E, and S identify GDP, inflation, exchange rate, and share price forecasts, whose dependent variables are \texttt{GDP} (Block 6), \texttt{HICPOV} (Block 8), \texttt{REER42} (Block 7) , and \texttt{SHIX} (Block 7). Entries without superscripts apply to all four targets. 
\end{minipage}   
    \end{table}

\subsubsection{Selection of Observed Predictors at CAs}

As a preliminary test, we estimate the number of factors using the criteria in \cite{AhnHorenstein2013}, see also the Supplement. The estimated number of factors ranges between 1 and 2, which is well in line with the findings in \cite{BarigozziEtAl2024} or \cite{MoricoStauskas2026}. This motivates the use of factor-based models for forecasting, and we apply the BICM, HQICM, and ICM to the following equation:
\begin{align}
y_{t+h}&=\+\theta'\*w_t+\+\beta'\*f_t +u_{t+h}
\end{align}

\noindent where $y_t$ is real GDP, Inflation, real Exchange rate or Share Prices. The vector $\*w_t$ is observed predictors including a constant, and $\*f_t$ is a vector of unobserved common factors approximated by cross-section averages or principal components. The selection criteria are applied to the training sample for the years 2000:Q3 to 2018:Q2. The observed variables, the contemporaneous values, $y_t$, the first lag, $y_{t-1}$ and the 8 cross-section averages create a total of over 8 million possible combinations. The step $h$  varies between 1, 2, and 4. Table \ref{tab:selection_results} summarizes the selection results for the observed variables with cross-section averages or principal components. \\

\begin{sidewaystable}[p]
\centering
\begin{minipage}{\linewidth}
\centering
\caption{Selected variables for euro-area forecasting}
\label{tab:selection_results}
\resizebox{\linewidth}{!}{%
\begin{tabular}{@{\extracolsep{4pt}} l*{13}{c} @{}}\hline\hline
& \multicolumn{6}{c}{Cross-Section Averages} &  \multicolumn{6}{c}{Principal Components} \\ \cline{1-1} \cline{2-7} \cline{8-13}
& \multicolumn{2}{c}{$h=1$} & \multicolumn{2}{c}{$h=2$} & \multicolumn{2}{c}{$h=4$} & \multicolumn{2}{c}{$h=1$} & \multicolumn{2}{c}{$h=2$} & \multicolumn{2}{c}{$h=4$} \\
Criterion & Selected Variables & Value & Selected Variables & Value & Selected Variables & Value & Selected Variables & Value & Selected Variables & Value & Selected Variables & Value \\ \cline{1-1} \cline{2-3} \cline{4-5} \cline{6-7} \cline{8-9} \cline{10-11} \cline{12-13}
\multicolumn{13}{c}{GDP}  \\ \cline{1-1} \cline{2-3} \cline{4-5} \cline{6-7} \cline{8-9} \cline{10-11} \cline{12-13}
BICM & CA(3) & -4.25 & CA(3) & 6.05 & CA(8) & 3.51 & PC(1) & -4.61 & PC(3) & -3.07 & PC(3) & -0.81 \\
HQICM & CA(3) & -6.32 & CA(3) & 3.97 & CA(8) & 1.44 & PC(1) & -6.69 & PC(3) & -5.15 & PC(3) & -2.89 \\
ICM & \(y_t\) ULCIN(4) & -12.38 & M1(7) & -1.26 & M1(7) & -0.95 & \(y_t\) ULCIN(4) & -12.38 & PC(3) & -3.07 & M1(7) & -0.95 \\
 \cline{1-1} \cline{2-3} \cline{4-5} \cline{6-7} \cline{8-9} \cline{10-11} \cline{12-13} \multicolumn{13}{c}{Inflation}\\ \cline{1-1} \cline{2-3} \cline{4-5} \cline{6-7} \cline{8-9} \cline{10-11} \cline{12-13} 
BICM & CA(8) & 0.22 & CA(5) & 2.48 & CA(5) & 3.88 & PC(1) & 2.94 & PC(1) & 3.88 & PC(5) & 6.03 \\
HQICM & CA(8) & -1.86 & CA(5) & 0.40 & CA(5) & 1.81 & PC(1) & 0.86 & PC(1) & 1.81 & PC(5) & 3.95 \\
ICM & TASSLLN(2) & -0.83 & CA(5) & 2.48 & CA(5) & 3.88 & TASSLLN(2) & -0.83 & PC(1) & 3.88 & PC(5) & 6.03 \\
 \cline{1-1} \cline{2-3} \cline{4-5} \cline{6-7} \cline{8-9} \cline{10-11} \cline{12-13} \multicolumn{13}{c}{Exchange Rate}\\ \cline{1-1} \cline{2-3} \cline{4-5} \cline{6-7} \cline{8-9} \cline{10-11} \cline{12-13} 
BICM & CA(2) & 5.51 & CA(2) & 6.07 & CA(5) & 4.39 & PC(6) & -0.63 & PC(2) & 5.70 & PC(1) & 4.32 \\
HQICM & CA(2) & 3.43 & CA(2) & 4.00 & CA(5) & 2.31 & PC(6) & -2.71 & PC(2) & 3.62 & PC(1) & 2.24 \\
ICM & TASSLLN(2) CA(6) & 3.59 & CA(2) & 6.07 & TEMP(5) & 4.11 & PC(6) & -0.63 & PC(2) & 5.70 & TEMP(5) & 4.11 \\
  \cline{1-1} \cline{2-3} \cline{4-5} \cline{6-7} \cline{8-9} \cline{10-11} \cline{12-13} \multicolumn{13}{c}{Shareprices}\\ \cline{1-1} \cline{2-3} \cline{4-5} \cline{6-7} \cline{8-9} \cline{10-11} \cline{12-13} 
BICM & CA(5) & 3.34 & CA(5) & 3.32 & CA(4) & 4.06 & PC(3) & 3.86 & PC(3) & 3.85 & PC(1) & 5.56 \\
HQICM & CA(5) & 1.26 & CA(5) & 1.25 & CA(4) & 1.98 & PC(3) & 1.79 & PC(3) & 1.77 & PC(1) & 3.49 \\
ICM & \(y_t\) & 1.09 & HICPOV(8) & 2.22 & CA(4) & 4.06 & \(y_t\) & 1.09 & HICPOV(8) & 2.22 & TASSLLN(2) & 5.11 \\
\hline\hline
\end{tabular}%
}
\begin{minipage}{\textwidth}
\scriptsize \textit{Notes}: $y_t$, the contemporaneous value of the dependent variable. Information criteria are defined as in Eq. \eqref{BICM}-\eqref{ICM}. CA(\#) refers to the cross-section average of the \#-th block. PC(\#) is the \#-th PC. 
ULCIN are labour costs in the industry, part of block 4; 
TEMP stands for Total domestic employment (Block 5);
M1 is narrow money (Block 7);
TASSLLN are Total economy assets: long-term loan (Block 2) and
HICPOV refers to the Overall Index of the Harmonised Index of Consumer Prices (Block 8). 
\end{minipage}
\end{minipage}
\end{sidewaystable}

\noindent We note that the ICM criterion tends to select from the observables, while the other two criteria select only either cross-section averages or principal components. This behaviour is expected since ICM prescribes the same penalty for the cross-section averages and observables. Hence, the increase in the penalty has to be offset by a reduction in the residual sum of squares, which appears to be larger for the observables. Since our dataset has unequal blocks, we replace $N$ with $\overline{N}$, where  $\overline{N}=14<<T=75$, the penalty of an additional factor using the BICM and HQICM is much smaller than for an additional observable, with $1/2\log(C_{N,T}^2)=\log(C_{N,T})=1.95$ vs $\log(T)=4.32$. Therefore selection from factors is favoured, as confirmed by our results. A mix of different block specific CA and principal components are selected. A mix of CA and observables is only once selected, ICM selects the total economy assets (TASSLLN, Block 2) and the CA of the national accounts block (Block 6).\\

\noindent In general, caution must be taken when interpreting the selection as a causal relationship or in terms of model selection. First of all, all three criteria optimize forecasting behaviour weighting the MSFE and the penalty. For the ICM it is also important, the correlation between the target variables and their lags is in most cases relatively high, for example 0.57 in the case of GDP. For example, the contemporaneous value bears a higher correlation to other observables and to a lesser degree factors than the 1 step ahead variable. This implies that once $y_t$ is selected, selecting an additional variable or factor becomes more unlikely.\footnote{The appendix presents results for the US using data from FRED-QD. Our findings are in line with those for the the EA area. HQICM and BICM tend to select PCs or CAs, while the ICM tends to select a mix of the CA/PC, first lag and observed variables. }\\

\noindent Higher order step ahead forecasts do not change the overall findings, ICM selects mostly observables while BICM and HQICM select CA or PCs. Moving from $h=1$ to $h=2$ or $h=4$, changes the selection. The selection of CA and PCs appear to be more conistent than the selection of observables. For example, for GDP the 1-step ahead forecast selects $y_t$ and ULCMN (Nominal Unit Labor Costs in Industry) while for higher order steps share prices (SHIX) and the overall HICP are selected. For $h=1$ and $h=2$, the BICM and HQICM select the CA of block 3 and for $h=4$ the CA of block 8.

\subsubsection{Forecasts}

Once the observed variables and cross-section averages are selected, we compute $h\in \{1,2,4 \}$ ahead forecasts using the selected CA and observed time series. We then compare our criteria based forecasts to a random walk and a naive model using out of sample RMSFE and the Diebold Mariano test \citep{Diebold1995}. The naive model includes the CA of all 8 blocks and the entire set of candidate variables as defined in Table \ref{tab:EmpApp1:Candidates}. The out-of-sample forecast for criterion $c\in \{HQICM, ICM, BICM \}$ and horizon $h$ is:

\begin{align}
\widehat{y}_{t+h}^{c}&=(\boldsymbol{\widehat{\theta}}^{c})'\*w_t^{c}+(\boldsymbol{\widehat{\beta}}^{c})'\widehat{\*f}_t^{c}
\end{align}
where $\+\w_t^{c}$ is the vector of selected observed predictors and $\widehat{\+\f}_t^{c}$ is the vector of selected cross-section averages for criterion $c$ and $t = 2018:Q3, \ldots, 2025:Q1-h$. The coefficients are estimated using a rolling window of 75\% of the sample.\\

\noindent We then compare the forecast using the RMSFE and the Diebold--Mariano (DM) test (see \citep{Diebold1995}). The DM test measures forecast accuracy and is based on the difference of the squared error between two competing models:

\begin{equation}
d_t=\widehat{u}_{A,t}^{2}-\widehat{u}_{B,t}^{2}, \label{eq:dmtest}
\end{equation}
where $\widehat{u}_{s,t} = \widehat{y}_{s,t}-y_t$ and $\widehat{y}_{s,t}$ is the forecast based on model $s\in \{A,B\}$. The null hypothesis is equal predictive accuracy,
$H_0:\mathbb{E}(d_t)=0$ against $H_1:\mathbb{E}(d_t)\neq0$. The test statistic is
\begin{equation}
DM=\sqrt{n}\widehat{\Omega}_d^{-1/2}\overline{d},
\end{equation}
with $n$ the number of out-of-sample observations, and $\widehat{\Omega}_d$ estimates a HAC robust (long-run) variance with $\widehat{\Omega}_d=2\sum_{l=1}^{L} \left(1-\frac{l}{L}\right) \hat{\gamma}_d(l)$ and $\hat{\gamma}_d(l)=\frac{1}{n}\sum_{t=l+1}^T(d_t-\bar{d})(d_{t-l}-\bar{d})$ and bandwidth $L=\lfloor{12\left(\frac{n}{100}\right)^{0.25}}\rfloor$. Under the null hypothesis, the test statistic is asymptotically standard normal distributed, $DM\overset{a}{\sim}\mathcal{N}(0,1)$.\footnote{We do not compare CA- and PC-based forecasts. It is well-known that the factor estimation error in PC is asymptotically highly non-trivial and requires a great care (see e.g. \citealp{fosten2016forecast}). Such error  in the CAs setting is described in \cite{stauwest2022tests}, although the tests explored in the latter study concern nested models only. As both settings hinge on slightly different assumptions, we avoid conflating CAs and PCs and risking the $DM$ statistic having a highly non-standard distribution.} A negative statistic favours model $A$, whereas a positive statistic favours model $B$.\\

\noindent The RMSFE are summarized in Table \ref{tab:f_rmse} and the results of the DM test in Table \ref{tab:f_dm}. For the 1-step-ahead forecasts, the RMSFEs across all four target series are smaller using factor based forecasts in comparison to the random walk and the naive model (with the exception of inflation). CA- and PC-based forecasts have a similar RMSFE for GDP and Share Prices. PCs perform marginally better, while CA-based forecasts have a marginally lower RMSFE in the case of Inflation and the Exchange Rate. The forecasts using the ICM criterion for the Exchange Rate also have an important interpretation: using CAs as candidates, the lag of the Exchange Rate is selected, while in the case of PCs, the 6th principal component is selected. The RMSFE is lower for the selection using an observed variable, again showcasing the importance the first lag has in terms of prediction. Another interesting finding is that forecasts of Inflation based on PC perform worse compared to the CA-based forecasts and a random walk. The performance of the naive model and the CA based forecasts using the BICM and HQICM are only marginally different (0.031 vs 0.034). In general, the performance gain from factor based forecasts diminishes for higher order forecasts. While the RMSFE for the exchange rate of factor based forecasts is smaller across all horizons, results for the other variables are less clear. For GDP, forecasts based on the naive model outperform all others for $h=2$, while for the 4-step-ahead forecast, the RMSFEs are close together. In the case of Inflation, CA-based forecasts are close to the naive model and the random walk, while PC based forecasts perform the worst. Share Prices are special: the factor-based forecasts outperform the random walk and the naive model, clearly at $h=1$ and $h=2$ (e.g., 1.415 for ICM at $h=1$, against 3.788 for the random walk and 8.658 for the naive model), and more narrowly at $h=4$. Overall, CA-based forecasts are competitive with or even better than PC-based ones: CA is the more accurate proxy for Inflation and the Exchange Rate at every horizon, the two are essentially equal for GDP and Share Prices at $h=1$.\\

\noindent For the DM test we focus on forecasts by CA based ICs. The previous findings are confirmed by the DM test in Table \ref{tab:f_dm}. With very few exceptions, CA based forecasts significantly outperform the random walk and the naive model for the exchange rate and shareprices. While CA based forecasts, beat the naive model for 1-step ahead GDP forecasts, remaining results for GDP as less clear cut. The same applies to inflation, where none of the statistics favour any model. 

\begin{table}[H]
\centering
\caption{RMSFE}
\label{tab:f_rmse}
\resizebox{\linewidth}{!}{
\begin{tabular}{@{\extracolsep{4pt}} l cc cc cc @{}}\hline\hline
Criterion & Cross-Section  & Principal   & Cross-Section  & Principal    & Cross-Section  & Principal    \\
& Averages & Components  & Averages & Components  & Averages & Components  \\
& \multicolumn{2}{c}{$h=1$} & \multicolumn{2}{c}{$h=2$} & \multicolumn{2}{c}{$h=4$}  \\ \cline{1-1} \cline{2-3} \cline{4-5} \cline{6-7} 
\multicolumn{7}{c}{GDP}  \\ \cline{1-1} \cline{2-3} \cline{4-5} \cline{6-7} 
BICM & 0.421 & 0.403 & 0.655 & 0.618 & 0.700 & 0.703 \\
HQICM & 0.421 & 0.403 & 0.655 & 0.618 & 0.700 & 0.703 \\
ICM & 0.361 & 0.361 & 0.654 & 0.618 & 0.682 & 0.682 \\
RW & \multicolumn{2}{c}{    0.703} & \multicolumn{2}{c}{    0.687} & \multicolumn{2}{c}{    0.685} \\ Naive & \multicolumn{2}{c}{    0.671} & \multicolumn{2}{c}{    0.446} & \multicolumn{2}{c}{    0.705} \\
 \cline{1-1} \cline{2-3} \cline{4-5} \cline{6-7} \multicolumn{7}{c}{Inflation}  \\ \cline{1-1} \cline{2-3} \cline{4-5} \cline{6-7} 
BICM & 0.034 & 0.125 & 0.087 & 0.120 & 0.084 & 0.139 \\
HQICM & 0.034 & 0.125 & 0.087 & 0.120 & 0.084 & 0.139 \\
ICM & 0.096 & 0.096 & 0.087 & 0.120 & 0.084 & 0.139 \\
RW & \multicolumn{2}{c}{    0.069} & \multicolumn{2}{c}{    0.072} & \multicolumn{2}{c}{    0.070} \\ Naive & \multicolumn{2}{c}{    0.031} & \multicolumn{2}{c}{    0.051} & \multicolumn{2}{c}{    0.070} \\
 \cline{1-1} \cline{2-3} \cline{4-5} \cline{6-7} \multicolumn{7}{c}{Exchange Rate}  \\ \cline{1-1} \cline{2-3} \cline{4-5} \cline{6-7} 
BICM & 0.656 & 0.653 & 0.597 & 0.604 & 0.618 & 0.841 \\
HQICM & 0.656 & 0.653 & 0.597 & 0.604 & 0.618 & 0.841 \\
ICM & 0.591 & 0.653 & 0.597 & 0.604 & 0.818 & 0.818 \\
RW & \multicolumn{2}{c}{    1.289} & \multicolumn{2}{c}{    1.623} & \multicolumn{2}{c}{    1.856} \\ Naive & \multicolumn{2}{c}{    1.363} & \multicolumn{2}{c}{    1.224} & \multicolumn{2}{c}{    4.765} \\
 \cline{1-1} \cline{2-3} \cline{4-5} \cline{6-7} \multicolumn{7}{c}{Shareprices} \\ \cline{1-1} \cline{2-3} \cline{4-5} \cline{6-7} 
BICM & 3.633 & 3.274 & 3.633 & 2.940 & 3.969 & 4.840 \\
HQICM & 3.633 & 3.274 & 3.633 & 2.940 & 3.969 & 4.840 \\
ICM & 1.415 & 1.415 & 4.371 & 4.371 & 3.969 & 3.892 \\
RW & \multicolumn{2}{c}{    3.788} & \multicolumn{2}{c}{    9.523} & \multicolumn{2}{c}{    4.831} \\ Naive  & \multicolumn{2}{c}{    8.658} & \multicolumn{2}{c}{    7.494} & \multicolumn{2}{c}{    5.864} \\  \hline\hline
\end{tabular}}
\begin{tablenotes}
\item \scriptsize \textit{Notes}: Root Mean Squared Forecast Error (RMSFE), scaled up by 1000. Information criteria are defined as in Eq. \eqref{BICM}-\eqref{ICM}. RW stands for random walk. Naive model includes the set of all candidates as defined in Table \eqref{tab:selection_results} and one cross-section averages per block.\end{tablenotes}
\end{table}

\begin{table}[H]
\centering
\caption{DM Test Results}
\label{tab:f_dm}
\resizebox{\linewidth}{!}{
\tiny
\begin{tabular}{@{\extracolsep{4pt}} l cc cc cc @{}}\hline\hline
Model (A)  & \multicolumn{6}{c}{Cross-Section Averages}     \\
Model (B) & Random & Naive & Random & Naive & Random & Naive \\ & Walk & Model & Walk & Model & Walk & Model \\   \hline
& \multicolumn{2}{c}{$h=1$} & \multicolumn{2}{c}{$h=2$} & \multicolumn{2}{c}{$h=4$}  \\ \cline{1-1} \cline{2-3} \cline{4-5} \cline{6-7} 
\multicolumn{7}{c}{GDP}  \\\cline{1-1} \cline{2-3} \cline{4-5} \cline{6-7} 
BICM & -1.300 & -2.133 & -0.094 & 0.687 & 0.027 & -0.037 \\
& (0.194) & (0.033) & (0.925) & (0.492) & (0.979) & (0.970) \\
HQICM & -1.300 & -2.133 & -0.094 & 0.687 & 0.027 & -0.037 \\
& (0.194) & (0.033) & (0.925) & (0.492) & (0.979) & (0.970) \\
ICM & -1.362 & -2.120 & -0.093 & 0.668 & -0.006 & -0.156 \\
& (0.173) & (0.034) & (0.926) & (0.504) & (0.996) & (0.876) \\
 \cline{1-1} \cline{2-3} \cline{4-5} \cline{6-7} \multicolumn{7}{c}{Inflation}  \\ \cline{1-1} \cline{2-3} \cline{4-5} \cline{6-7} 
BICM & -1.652 & 0.162 & 0.546 & 0.687 & 0.348 & 0.446 \\
& (0.098) & (0.871) & (0.585) & (0.492) & (0.727) & (0.656) \\
HQICM & -1.652 & 0.162 & 0.546 & 0.687 & 0.348 & 0.446 \\
& (0.098) & (0.871) & (0.585) & (0.492) & (0.727) & (0.656) \\
ICM & 1.053 & 1.319 & 0.546 & 0.687 & 0.348 & 0.446 \\
& (0.292) & (0.187) & (0.585) & (0.492) & (0.727) & (0.656) \\
 \cline{1-1} \cline{2-3} \cline{4-5} \cline{6-7} \multicolumn{7}{c}{Exchange Rate}  \\ \cline{1-1} \cline{2-3} \cline{4-5} \cline{6-7} 
BICM & -2.883 & -1.745 & -3.770 & -3.567 & -3.618 & -1.466 \\
& (0.004) & (0.081) & (0.000) & (0.000) & (0.000) & (0.143) \\
HQICM & -2.883 & -1.745 & -3.770 & -3.567 & -3.618 & -1.466 \\
& (0.004) & (0.081) & (0.000) & (0.000) & (0.000) & (0.143) \\
ICM & -2.722 & -1.998 & -3.770 & -3.567 & -2.759 & -1.428 \\
& (0.006) & (0.046) & (0.000) & (0.000) & (0.006) & (0.153) \\
 \cline{1-1} \cline{2-3} \cline{4-5} \cline{6-7} \multicolumn{7}{c}{Shareprices} \\ \cline{1-1} \cline{2-3} \cline{4-5} \cline{6-7} 
BICM & -0.322 & -4.015 & -3.676 & -2.401 & -0.679 & -1.038 \\
& (0.748) & (0.000) & (0.000) & (0.016) & (0.497) & (0.299) \\
HQICM & -0.322 & -4.015 & -3.676 & -2.401 & -0.679 & -1.038 \\
& (0.748) & (0.000) & (0.000) & (0.016) & (0.497) & (0.299) \\
ICM & -4.908 & -5.125 & -3.609 & -2.420 & -0.679 & -1.038 \\
& (0.000) & (0.000) & (0.000) & (0.016) & (0.497) & (0.299) \\
\hline\hline
\end{tabular}}
\begin{tablenotes}
\item \scriptsize \textit{Notes}: Diebold-Mario test as defined by Eq. \eqref{eq:dmtest}. p-values in parenthesis. A negative statistic favours model $A$, whereas a positive statistic favours model $B$. Naive model includes the set of all candidates as defined in Table \eqref{tab:selection_results} and one cross- section average per block.
\end{tablenotes}
\end{table}

\section{Conclusion}
Previous studies have considered information criteria to select CAs that are sufficient to proxy the factor space. They focus on classical panel data models with interactive effects. Instead, we investigate factor augmented forecasts, where possibilities of IC to select CAs have not been explored, although the continuous advancement of macroeconomic databases with grouped variables calls for a need to select factor estimates. Forecasting presents new problems, such as uncertainty about observed predictors or the presence of factors that are irrelevant for forecasting the target series. We show the consistency of IC, which jointly selects the observables and the minimal set of CAs, while also being able to leave out the irrelevant factors. We also show that selecting the observables is affected by the factor estimation error, which corroborates a similar finding in the PC setting. Finally, we verify the gains from the selection of the observables and CAs in the empirical exercise on the novel EA-MD-QD dataset. 
\newpage
\bibliographystyle{apalike}  

\bibliography{sample}
\end{document}